\documentclass[trackchanges, twocolumn]{aastex701}

\usepackage{graphicx}
\usepackage{subcaption}
\usepackage[normalem]{ulem}
\definecolor{darkgreen}{RGB}{0,128,0}
\definecolor{darkblue}{RGB}{0,0,255}
\definecolor{darkcyan}{RGB}{0,139,139}
\definecolor{darkbrown}{RGB}{139,69,19}
\definecolor{darkgray}{RGB}{169,169,169}
\definecolor{blacktext}{RGB}{0,0,0}
\definecolor{ForestGreen}{RGB}{34,200,34}

\newcommand{\kms}{\ensuremath{\,\mathrm{km\ s}^{-1}}}
\newcommand{\msun}{\ensuremath{\,M_\odot}}

\begin{document}

\title{Did a parent dwarf galaxy produce the spur and cocoon in the accreted globular cluster stream GD-1?}

\correspondingauthor{Brigette Segovia}

\author[orcid=0009-0007-0096-0553,sname='Segovia']{Brigette Segovia}
\affiliation{Department of Astronomy, University of Michigan,
1085 S. University Ave., Ann Arbor, MI 48109, USA}
\email[show]{bsegovia@umich.edu}  

\author[orcid=0000-0002-6257-23412,sname='Valluri']{Monica Valluri} 
\affiliation{Department of Astronomy, University of Michigan,
1085 S. University Ave., Ann Arbor, MI 48109, USA}
\email{mvalluri@umich.edu}

\author[orcid=0000-0002-5970-2563,sname='Chen']{Yingtian Chen} 
\affiliation{Department of Astronomy, University of Michigan,
1085 S. University Ave., Ann Arbor, MI 48109, USA}
\affiliation{Center for Cosmology and AstroParticle Physics (CCAPP), The Ohio State University, Columbus, OH 43210, USA}
\affiliation{Department of Astronomy, The Ohio State University, Columbus, OH 43210, USA}
\email{chen.15712@osu.edu}

\begin{abstract}

A significant fraction of  Milky Way (MW)  globular clusters (GCs) are believed to have formed in dwarf galaxies (DGs) that were subsequently accreted by our Galaxy. The morphology and kinematic structure of their tidal streams depend on the properties of their parent dark matter (DM) halos which affect both early tidal evolution and subsequent interactions with the GC stream. We use the particle spray framework to evolve a GC and its tidal debris in a composite potential consisting of a static MW-like potential and time-evolving parent dwarf DM halo. We examine how the mass, inner density profile, and relative orbit of the GC--DG pair influence the morphology and kinematics of a GD-1-like tidal stream. The most striking result of our simulations is that for a broad range of initial conditions, interactions between a GC and its parent DG provide a plausible mechanism for producing GD-1-like features such as the ``spur'', multiple gaps, and a kinematically hot ``cocoon''. These features arise from early tidal heating in the parent DG or repeated encounters between the stream and the evolving parent or both. These results suggest that some features commonly attributed to encounters with unusually compact DM subhalos may instead reflect the formation history of the accreted GC and its tidal stream. Future applications of this mechanism to model the complex morphological features observed in streams like GD-1 will enable us to set constraints on the properties of the parent DG and the evolutionary history of the GC.

\medskip

\end{abstract}

\section{Introduction}

Stellar streams form when a globular cluster (GC) or dwarf galaxy (DG) is accreted into a more massive galaxy such as the Milky Way (MW) and undergoes tidal disruption. Owing to their long dynamical times and low internal velocity dispersions, stellar streams are sensitive probes of the MW potential and have been used to constrain its mass distribution and shape. Their morphology, precession, and kinematics encode the underlying gravitational field, as shown in foundational studies and more recent applications \citep{Helmi:2004, Johnston:2005Sagittarius, Law:2010, Koposov:2010, Bovy:2016, Malhan:2019, Palau:2024, Ibata:2024, Nibauer:2025}.

In addition to mapping the smooth Galactic potential, streams are susceptible to perturbations from DM substructure such as DM subhalos. In the standard cosmological framework, DM subhalos with masses $10^5$--$10^8 M_{\odot}$ are expected to be abundant; their mass function and density profiles depend on the underlying DM model \citep{Springel:2008, diemand:2008, bullock:2017, Banik:2018, Banik:2021}. Stellar streams can therefore directly probe these model dependent properties through the gravitational signatures that subhalos imprint on stream phase space. The widths of tidal tails in configuration space (i.e., their spatial distribution), velocity space, and in energy and angular momentum are altered on encounters with DM subhalos \citep{Ibata:2002Substructure, Johnston:2002LumpyHalo, Gaskins&Valluri:2008}. 
Encounters with substructure can also generate underdensities (gaps) \citep{Yoon:2011}, and displace stars into off-track features  called ``spurs'' \citep{Bonaca:2019}. In addition, subhalo impacts can produce broader and kinematically hotter components called ``cocoons'' \citep{Malhan:2019_Cocoon, Carlberg:2023, Carlberg:2025}. Thus there is an established theoretical basis for interpreting stream broadening, velocity dispersion increases, gaps, and morphological distortions as signatures of encounters with dark (starless) subhalos.

In addition to localized perturbations, the broader dynamical context of stream formation can also shape present day morphology. Complex stream morphologies can arise from multiple different mechanisms, including perturbations from a time-dependent and asymmetric host potential \citep{Arora:2026}, massive satellite passages such as those associated with the LMC or Sagittarius \citep{Dillamore:2022, Brooks:2025}, the Galactic bar \citep{Erkal:2017, Pearson:2017}, chaotic orbits \citep{Price-Whelan:2016}, orbital resonances \citep{Yavetz:2021}, and epicyclic overdensities generated during stripping \citep{Kupper:2010}. Using cosmological N-body simulations of star clusters embedded in merging DM subhalos, \cite{Carlberg:2020} showed that streams born inside DG subhalos initially form as thick, dynamically heated structures before re-forming thin, cold streams once the parent subhalo is disrupted within the MW halo.  We refer hereafter to such GCs and their streams as ``ex-situ'' or ``accreted'' in contrast with ``in-situ'' GCs, which were born in the MW and primarily evolve in its relatively smooth potential. These simulations demonstrated that early-time stripping inside a DG produces a diffuse stellar envelope (i.e., a cocoon) surrounding the thin stream, and that low-mass subhalos can imprint statistically significant density variations along the stream on degree scales. 

\subsection{The GD-1 Tidal Stream \label{sec:intro_GD1}}

GD-1, first identified by \cite{Grillmair:2006}, is one of the longest known stellar streams in the MW halo \citep{PriceWhelan2018GD1}. It lies at a heliocentric distance of $\sim 10$ kpc and has  a galactocentric pericenter (apocentric) radius of $\sim 14$~kpc ($\sim 21$~kpc),  and extends over more than $100^\circ$ on the sky \citep{Koposov:2010, PriceWhelan2018GD1, Bonaca:2019, Bonaca_2020}.

GD-1 shows several gaps (localized underdensities) \citep{Carlberg&Grillmair:2013, deBoer:2020, Ibata:2020}, and an off-track feature, spur,  consisting of stars displaced from the main track \citep{PriceWhelan2018GD1, Adams:2025,Tavangar:2025}.  Additionally, \cite{Malhan:2019_Cocoon} detected a physically broader secondary cocoon component around GD-1 at $5\sigma$ significance and measured its width to be $\gtrsim 100$~pc compared to $\sim 10$~pc for the thin component. Subsequent analyses have confirmed an ever broader cocoon that has kinematics and metallicity that clearly imply that it is associated with the same progenitor as the thin stream rather than with a background stellar population \citep{Ibata:2024, Valluri:2025, Emma:2026}. 

The complexity of structure and kinematics seen in the GD-1 stream is difficult to reconcile with the evolution of an isolated in-situ GC in a smooth Galactic potential, and may instead reflect perturbations from additional mechanisms, such as a time-evolving or asymmetric host potential, dark substructure, or a parent dwarf halo. While epicyclic overdensities and small-scale density variations may arise naturally \citep{Kupper:2010}, in-situ  GC streams remain thin and dynamically cold, and do not naturally produce the spur or the extended, diffuse cocoon-like structures observed around GD-1. 

Several explanations for the GD-1 spur, such as encounters with GCs \citep{Doke:2022} or other baryonic perturbers such as molecular clouds \citep{Bonaca:2019} have been considered but ruled out. The current leading explanation for the spur and associated gap feature is a past encounter with a DM subhalo of mass $10^6-10^8$\msun\ \citep{Bonaca:2019}. However, such an interpretation is in tension with standard $\Lambda$CDM expectations since it also requires the perturber to have a central concentration $2-3\sigma$ higher than the expected densities of $\Lambda$CDM subhalos in this mass range \citep{Bonaca:2019, Diemer:2019}. This motivates the exploration of alternative formation scenarios.

The tension between the inferred compactness of the GD-1 perturber and standard $\Lambda$CDM expectations connects to the broader diversity of inner density profiles inferred for DGs \citep[for a review see][]{bullock:2017, Sales:2022}. While DM-only cosmological simulations predict that $\Lambda$CDM halos should  possess centrally concentrated density cusps, observations of DGs in the Local Group often favor shallower, cored density profiles \citep{Blok:2010}. Cores and shallower cusps can form as a result of baryonic feedback \citep[e.g.,][]{Pontzen:2012,Lazar:2020} or may imply alternative forms of DM, such as self-interacting DM \citep[e.g.,][]{Tulin_Yu:2018} or fuzzy DM \citep[e.g.,][]{Hu:2000, Hui:2021}. 

Controlled simulations by \cite{Malhan:2021} established that streams arising from accreted GCs retain the dynamical imprint of the parent DG's mass and central density profile due to a two-stage tidal heating process. This two stage heating includes (1) an early pre-accretion tidal heating phase  when the GC is bound to the DG and both are far away from the Galaxy, (2) a phase, after their infall into the MW, where they travel on similar orbits and the GC stream can experience repeated encounters with the DG. \cite{Malhan:2021} carried out a large suite of $\sim 100$ N-body simulations (with both the GC and DG represented by N-body distributions) in a smooth MW-like potential. They simulated both cuspy and cored DM halos with masses of $10^8$\msun\, and $10^9$\msun\, but restricted their study to low-eccentricity orbits initialized at $\sim 60$~kpc. They included a pre-heating phase lasting 3-4~Gyr where the DG-GC pair evolved in isolation after which they were placed in a MW like potential. They found that  streams from GCs born in DGs with cuspy DM halos ($\gamma = 1$, see Equation \ref{eq:dehnen_density}) tend to be kinematically hotter and thicker than those formed in cored halos ($\gamma = 0$), which remain thinner and colder. This distinction arises from the differing tidal fields and orbital evolution imposed by the inner DM distribution of the parent DG.

Motivated by the general idea proposed by \cite{Malhan:2021}, we investigate how GC–DG interactions shape the observed morphology and kinematics of an accreted GC stream with orbital properties similar to that of the GD-1 tidal stream. 
Both GD-1's low metallicity ([Fe/H]$\sim -2.3$) \citep[][]{Malhan:2019_Cocoon, Ibata:2024,Valluri:2025}
and the fact that it is currently on a retrograde orbit relative to the MW disk \citep{Koposov:2010}, are evidence that the GD-1 stream's progenitor GC was accreted and not born in-situ. Hence, we focus on reproducing the  observed features, such as the spur, multiple gaps, and cocoon to determine if these can be explained by the \citet{Malhan:2021} scenario.

In this work we analyze halos with initial masses $10^9 - 10^{10}$\msun\, consistent with the mass range of DGs observed or expected to host GCs \citep{Boylan-Kolchin:2017, Forbes:2018, Carlsten:2022, Chen:2023, Doppel:2023}. We focus on the same two limiting cases of cuspy ($\gamma=1$) and cored ($\gamma=0$) density profiles.  In reality it is likely that the DG and its GC would have fallen in from the virial radius on a fairly eccentric orbit and sunk to the current location of GD-1 via dynamical friction (acting on the more massive parent DG), simultaneously making its orbit less eccentric \citep{BT:2008}. Since dynamical friction on the DG depends on its mass and mass-loss rate it would require significant experimentation to produce an accreted GC stream with an orbit like GD-1 hence we do not include it in this work. Given that our goal is to assess if the observed features of the GD-1 stream can be produced in the scenario described above, we initialize each GC inside a parent DG halo and place the combined GC--DG system on an {\em  orbit in the MW potential similar to the current orbit of the GD-1 tidal stream:} with mean galactocentric radius $\sim 17$~kpc, eccentricity $\epsilon \sim 0.4$. 
No pre-existing stellar stream is included: stars are stripped from the GC during its coupled evolution in the combined DG and MW potentials. As the DG loses mass and the GC becomes unbound from it, the remnant DG may subsequently undergo repeated passages near the developing stream. These later interactions resemble repeated stream--subhalo encounters, but with the important distinction that the perturbing halo is the former host of the stream progenitor and therefore begins on a dynamically correlated, nearly co-orbital trajectory. Since the remnant DG is on a similar orbit to the GC stream, the relative velocity between the DG and stream is smaller, hence the duration of each encounter is longer than for encounters between the stream and a random DM subhalo in the \citet{Bonaca:2019} scenario. This  means that less massive and not unusually dense DM subhalo can produce as great a stream perturbation as the random encounter with denser, more massive dark subhalo. Although we do not implement a ``pre-heating phase" we find that for certain GC orbital parameters and DG masses, the GC stays bound to the DG to produce a cocoon-like structure resembling that produced via pre-heating. We defer to future work a study of the full evolution of the DG--GC system from the MW’s virial radius to GD-1’s current orbit, including the effects of dynamical friction.

Due to tidal disruption, the DG's mass and consequently its tidal effects on the GC stream also evolve. To model this process, we combine N-body simulations, which capture the mass loss and structural evolution of the parent DG's halo, with a particle-spray method \citep{Varghese:2011, Kupper:2012, Lane:2012, Fardal:2015, Roberts:2025, Chen:2025} to generate the GC stellar stream. This approach allows us to quantify how the parent halo’s mass and inner density profile influence the final stream morphology, while simultaneously allowing us to run multiple stream iterations efficiently. Our goal is not to reproduce GD-1 in detail, nor to implement all phases of its evolution to its current state, but to test whether tidal interactions between the GC and DG can produce GD-1-like features under controlled conditions.

This paper is organized as follows. In Section~\ref{sec:methods_sims}, we describe the N-body simulations used to determine the evolutionary properties of the infalling DM halos, as well as the particle-spray framework used to generate the stellar streams. In Section~\ref{sec:methods_quantifying_stream_properties} we outline the methods used to quantify stream morphology, including the transverse physical width, velocity dispersions parallel and perpendicular to the stream, line of sight velocity dispersion, angular momentum dispersion, and number of gaps. In Section~\ref{sec:results}, we present the resulting stream morphologies and their dependence on halo mass, density profile, and the initial orbital configuration of the GC--halo system. Finally, in Section~\ref{sec:discussion}, we discuss the implications of our findings for the GD-1 stream and  the possible  role of its parent DG's  halo in shaping its observed properties.

\section{ Simulations \label{sec:methods_sims}}

To simulate the GC streams  we use the particle spray method, a computationally efficient technique \citep{Varghese:2011, Kupper:2012, Lane:2012, Bonaca:2014, Gibbons:2014, Fardal:2015, Roberts:2025, Chen:2025}. In this method, the orbit of the GC is first integrated in an external potential, and tracer particles representing stars tidally stripped from the GC are released near its Lagrange points.

In this work, we adapt the recent particle spray implementation of \cite{Chen:2025}, to include the gravitational influence of both the MW potential and a time-evolving DG halo on a GC stream; released tracer particles are integrated in the combined MW+DG+GC potential. We retain the standard radial particle spray prescription for the initial escape conditions: the effective tidal radius is computed from the GC mass, its instantaneous orbital angular speed, and the radial curvature of the MW potential evaluated at the GC position. This radius sets the scale of the release positions, whose angular offsets are prescribed by \cite{Chen:2025}, relative to the instantaneous Galactocentric radial direction. We do not diagonalize the full tidal tensor or align the escape points with the eigenvector corresponding to its maximum eigenvalue. This setup allows us to investigate how the time-evolving DG potential affects the subsequent evolution and morphology of the stream.

In our simulations  the DG  is represented only by its DM distribution and we do not include a stellar distribution. Since many DGs of the MW are DM dominated this is not bad approximation. Since our simulations include the gravitational influence of the parent DG, which is also experiencing tidal disruption in the MW potential, both the mass and central density profile of the DG evolve with time. This  influences both the early tidal stripping from the GC as well as the subsequent evolution of the GC stream. A more massive DG exerts a stronger gravitational influence on both the GC orbit and the trajectories of stars that are tidally stripped from the cluster.

To estimate the evolution of the mass and density profile of the parent DG we perform a series of N-body simulations (see Sec.~\ref{sec:N-body_sim}) of isolated DG models orbiting in the MW potential on GD-1-like trajectories over an evolution timescale of $\sim 3$ Gyrs.   These N-body simulations are used solely to determine the time evolution of the {\it bound mass} and half-mass radius of the bound particles of the DG (hereafter, {\it bound radius}). The evolution time is based on the simulations  of \citet{Gialluca2021} who evolved GD-1-like streams for various times between $2-5$~Gyr and showed that the width and velocity dispersion of the thin stream component were best matched by an evolution time of $\sim3.19$~Gyr. We also tried 6~Gyr evolution times, which gave results similar to $\sim 3$~Gyr. This is discussed further in Section~\ref{sec:discussion}.

The MW is treated as a time independent external potential.
We use the \texttt{MWPotential2014 } potential from \cite{Bovy:2015} as provided by the AGAMA galactic dynamics toolbox \citep{Vasiliev:2018}\footnote{Up-to-date documentation available at: \url{https://github.com/GalacticDynamics-Oxford/Agama/blob/master/doc/reference.pdf}}. 
The potential model consists of three components. First a spherical bulge of mass $M_b= 0.5\times 10^{10}$\msun\ modeled as a power-law density profile with an exponent of $-1.8$ and a cut-off radius of 1.9 kpc.
Second, a disk of mass $M_d = 6.8\times 10^{10}$\msun\ that is modeled as a Miyamoto-Nagai potential \citep{Miyamoto_Nagai_1975} with radial scale length $a=3$~kpc and vertical scale height $b=0.28$~kpc, and finally a dark-matter halo described by a NFW potential \citep{NFW:1997} with a virial mass $M_{200} = 0.8\times 10^{12}$\msun, scale radius $r_s= 16$~kpc and concentration parameter $c=15.3$.

\subsection{N-Body Simulations of the Parent Dwarf Galaxy}
\label{sec:N-body_sim}

The parent DGs are modeled only by their DM distributions with initial masses in the range $10^9 - 10^{10} M_{\odot}$. This range of masses is chosen because  DGs in this mass range are expected to form GCs with the low metallicity observed in GD-1 ([Fe/H]$\sim -2.3$). 

The N-body model of the DM halo of the parent DG is initialized as a spherical isotropic distribution function with a Dehnen density profile \citep{Dehnen:1993} given by:
\begin{equation}
\label{eq:dehnen_density}
    \rho(r) = \frac{(3-\gamma)M}{4\pi}\frac{a}{r^{\gamma}(r+a)^{4-\gamma}},
\end{equation}
where $M$ is the total mass of the halo, $\gamma$ is the power law slope of the inner density profile, and $a$ is the scale radius.  We use the Dehnen potential as it allows us to vary the inner slope $\gamma$ of the density profile allowing us to mimic both cuspy and cored central density profiles for the parent DG. The Dehnen profile is also chosen because it has an outer density profile that declines as $r^{-4}$ and therefore has a finite mass. DM halos in cosmological simulations have NFW profiles \citep{NFW:1997} with outer density profiles that decline as $r^{-3}$, and require an additional choice of a truncation radius in N-body simulations.

To determine the scale radius of the Dehnen profile, we assume that the halo mass $M$ corresponds to the virial mass $M_{200}$ of an equivalent NFW halo. We then compute the NFW scale radius $r_s$ from the virial mass and concentration parameter $c_{200}$ using the relations given by \citet{Moline:2017}. We set the Dehnen scale radius equal to this value, i.e., $a = r_s$, thereby ensuring that the initial characteristic scale of the Dehnen halo matches that of the corresponding NFW halo (see Appendix~\ref{app:scale_radius} for details).

We run N-body simulations of the parent DG's DM halo  with the parent DG initialized at Galactocentric phase space coordinates \footnote{We used Astropy's default parameters for the Galactocentric coordinate system (default set “v5.3.4”).} $\mathbf{X} = (-3.41, 13.00, 9.58)$~kpc and $\mathbf{\dot{X}} = (-200.4, -162.6, 13.9)$\kms\ following  \cite{Koposov:2010}.

Starting from the above phase space coordinates for the DG and evolving for $\sim 3$ Gyr places the DG at  $\mathbf{X_{z=0}} = [-15.269, -3.896, 5.593]$ kpc and 
$\mathbf{\dot{X}_{z=0}}= [-71.4, -225.2, -105.8]$ \kms\
at the present time, which is close to the estimated phase space coordinates of the GD-1 progenitor proposed by \cite{WebbBovy:2019}. Since the displacement between the GC and the DG is small and the DG in the N-body simulations evolves slightly differently from a test particle GC, these initial phase space coordinates should be interpreted as illustrative  rather than definitive. 

The DM halos have initial total masses of $M_\mathrm{halo}=10^9$, $10^{9.5}$, and $10^{10} M_{\odot}$ and $10^6$ particles per halo. We use {\tt pyfalc0n}, the python wrapper code for {\tt falc0n}, the fast-multipole N-body force algorithm of complexity O(N) \citep[falcON,][]{Dehnen:2002,Dehnen:2014} with a leapfrog integrator to evolve the trajectories of all N-body particles as implemented in the AGAMA galactic dynamics toolbox \citep{Vasiliev:2018}. We adopt a fixed gravitational softening length of $\epsilon_\mathrm{soft} = 7.87$~pc supplied directly to the \texttt{pyfalc0n} gravity solver. The virial quantities and equivalent NFW scale radius are computed separately for each halo mass, as described above. Although our softening is smaller than the `optimal' value of \citet{Power:2003} ($\approx90$--$200$~pc for our halos), they show that converged results are still obtained for smaller $\epsilon$ provided the timestep is reduced accordingly; our timestep is $\sim$6 times shorter than their criterion.

We assessed the choice of softening length by evolving the $M_\mathrm{halo}=10^9$ and $10^{10},M_\odot$ halos in isolation for $3$~Gyr, each initialized with its respective scale radius and represented by $N=10^6$ particles, using a timestep of $\Delta t\simeq0.049$~Myr. We tested several softening lengths and compared their performance by monitoring energy conservation and the evolution of the DG's density profile. These comparisons favored $\epsilon_\mathrm{soft}=7.87$~pc, which provided the best overall performance across the different halo models according to these diagnostics.

\begin{figure*}[t!]
  \centering
  {\includegraphics[width=\textwidth]{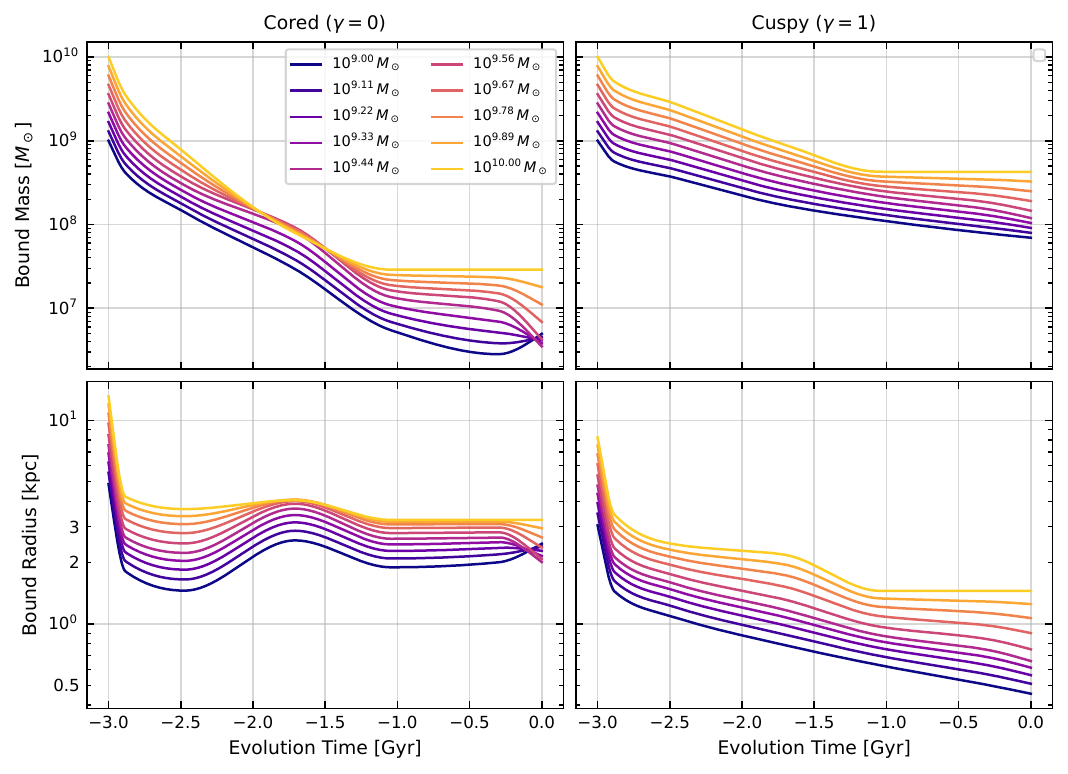}}
  \caption{Bound mass (top row) and bound radius (bottom row) for DM halos with cored (left) and cuspy (right) profiles as a function of time. The initial mass and radius of the DM halos interpolated are between $10^9 M_{\odot}$(darkest purple) and $10^{10} M_{\odot}$(lightest yellow). It is evident that the cored DM Halo becomes disrupted more rapidly than the cuspy case,  as previously shown by \cite{Errani:2025}. The flattening of the curves after $\sim 2$Gyr of evolution is a result of our simulation resolution.}
  \label{fig:bound-mass-evolution}
\end{figure*}

\subsubsection{Bound Mass and Radius for the DM Halos \label{sec:boundmass_radius}}

We compute the bound mass and bound radius of each DM halo after each completed integration timestep. We first estimate the halo center and bulk velocity using the 100 particles with the lowest gravitational potential. The median positions and velocities define  $\mathbf{x_{center}}$ and $\mathbf{v_{center}}$, respectively.

We classify a particle as bound if its specific energy in the frame moving with the halo bulk velocity is negative: $E=\Phi+\frac{1}{2}|v_i-v_\mathrm{center}|^2<0$ where $v_i$ is the velocity of each particle and $\Phi$ is the gravitational potential generated by all satellite-origin particles. We refine the center and bulk velocity using up to 100 particles with the lowest gravitational potential among those currently classified as bound, and then reassess the bound classification. We perform at most 10 iterations, stopping earlier if the center and bulk velocity converge. The potential is held fixed only within these centering iterations at a given integration step, while evolving throughout the simulation. Thus, this procedure refines the center and bulk velocity without successively removing unbound particles and recomputing the potential from the remaining subset.

Since the parent DG is initially placed at a galactocentric radius comparable to that of the current GD-1 stream ($\sim 16.5$~kpc), rather than being evolved from the MW's virial radius, it experiences a large initial mass loss. At 0.5~Gyr, the $10^{10}\,M_\odot$ halo has lost $91.8\%$ (cored) and $71.2\%$ (cuspy) of its initial mass, while the $10^{9}\,M_\odot$ halo has lost $85.0\%$ (cored) and $62.7\%$ (cuspy) of its intial mass. We confirm that the mass lost in each of these cases is approximately equal to the mass located outside the tidal radius at the DG’s initial position in the MW potential.

Using the final set of bound particles at each timesttep we sort the particles by distance from the DG center and determine the radius enclosing half the total bound mass of each halo. This  half-mass radius is defined as the ``bound radius'' of the halo.

Figure~\ref{fig:bound-mass-evolution} shows the evolution of bound mass (top panels) and bound radius (bottom panels) as a function of time for N-body simulations of the cuspy ($\gamma = 1$) and cored ($\gamma = 0$) halos with initial masses spanning $M_\mathrm{halo}=10^9-10^{10}$\msun. Both quantities exhibit a steady decrease over time with some fluctuations. These fluctuations may partly reflect the surviving DM halo passing through the previously stripped material  temporarily satisfying the energy-based bound criterion described above. 

Although semi-analytic tidal-stripping tracks provide useful descriptions of subhalo mass loss \citep[e.g.,][]{Green:2019, Errani:2021}, we use the mass-loss histories measured directly from our N-body simulations because these tracks are computed for the specific Dehnen profiles, inner slopes, scale radii, and orbits adopted in this work. This is particularly important because published tidal tracks are commonly calibrated for NFW-like subhalos and may not capture the mass-loss histories of the shallower cored Dehnen halos on the GD-1-like orbit considered here.

For each density profile, we use the three simulated initial halo masses to construct interpolating functions for the bound mass
$M_{\mathrm{bound}}(M_{\mathrm{halo}},t)$ and bound radius $R_{\mathrm{bound}}(M_{\mathrm{halo}},t)$, where $t$ denotes the elapsed simulation time. For each simulated initial mass, we interpolate the time evolution of the bound mass and bound radius using a piecewise cubic Hermite interpolating polynomial (PCHIP), implemented with \texttt{scipy.interpolate.PchipInterpolator} \citep{Fritsch:1984, Virtanen:2020}. This method provides a smooth cubic interpolation while preserving the monotonic behavior of the mass-loss curves (see Fig.~\ref{fig:bound-mass-evolution}). 

To evaluate the bound mass and radius for halo masses that were not explicitly simulated, we then perform a linear interpolation between the different halo-mass tracks. This procedure provides a two-dimensional interpolation in halo mass and time, allowing us to determine $M_{\mathrm{bound}}$ and $R_{\mathrm{bound}}$ for any halo mass within our simulated range and at any point in the time series. The resulting values are then used to prescribe the evolution of the parent DG potential in AGAMA for our particle-spray stream simulations.

\subsection{Particle Spray Simulations}
\label{sec:particle_spray_}
The GD-1 like GC streams are generated with the particle-spray method of \cite{Chen:2025} with the additional DG modification described in Sec.~\ref{sec:boundmass_radius}. This prescription ejects tracer particles through a multivariate Gaussian phase space distribution calibrated to N-body simulations of tidally disrupting GCs. This N-body-calibrated prescription improves the agreement between particle spray models and full N-body streams in both morphology and kinematics \citep[e.g., see comparisons of particle-spray with N-body simulations in][]{Cook:2026}. For details on the specific improvements made to the particle-spray methodology, we refer readers to \cite{Chen:2025}. 

The N-body simulations of ex-situ GC streams by \cite{Malhan:2021} showed that several stream properties, including the physical width, velocity dispersion, and angular momentum dispersion, correlate with the properties of the DM halo of the DG that originally hosted the cluster.  Generating GC streams with a particle-spray algorithm is much faster than using N-body simulations enabling the production of hundreds of streams at a fraction of the computational cost of full N-body simulations, allowing us to explore the effects of changes in initial DM halo parameters (mass, cusp slope $\gamma$ and orbit relative to the GC).  

 For the particle-spray implementation used in this paper the mass of the progenitor GC does not change with time and is set at $10^5$\msun ($10^5$ total particles represent each stream). We initialized the GC at galactocentric phase space coordinates $\mathbf{X} = (-15.269, -3.896, 5.593)$ kpc and $\mathbf{\dot{X}} = (-71.417, -225.151, -105.759)$\kms. We then  place the parent DG  with a position  offset of $\delta r$  (in the galactocentric $x$ or $y$ directions)  and a velocity offset of $\delta v_t$ that is perpendicular to the direction of the positional offset. These offsets in galactocentric coordinates are relative to the GC's phase space coordinates at $t\approx-3$~Gyr (the starting time of the simulations).  Note that although we used similar initial positions for the parent DG in the N-body simulations in Section~\ref{sec:N-body_sim}, those simulations were only used to estimate the bound mass and bound radius of the DG as a function of time.

The initial velocity offsets between the perturber and the GC are calculated assuming that the GC is orbiting the center of its parent DG on an orbit with eccentricities $e = 0.4, 0.6, 0.8$.  We focus primarily on $e=0.6$ which is the typical orbital eccentricity of GCs in host galaxies \citep{Chen:2022} but also show some results for other eccentricities (see Sec. \ref{sec:eccentricity}). The GC is assumed to be launched at a distance $\delta r$ from the parent DG with $\delta r/r_s = 0.5, 1.0, 1.5, 2.0$ where $r_s$ is DG's scale radius. We then assume that this position corresponds to the apocenter of the GC's orbit around the parent DG and that it is moving in the same plane as the DG. This implies that the GC and the DG only differ by $\delta v_t$ perpendicular to the direction of the radial offset by $\delta v_t = v_\mathrm{apo}$, the tangential velocity of the GC with respect to the center of the DG at apocenter.  Using energy conservation arguments in the DG potential we calculate,
\begin{equation}
\delta v_t=v_\mathrm{apo} = \sqrt{\left[\Phi(r_\mathrm{apo}) - \Phi(r_\mathrm{peri})\right]\frac{(1-e)^2}{2e}},
\end{equation}
where $r_\mathrm{apo} = \delta r$, $\Phi$ is the gravitational potential of the DG and $e$ is the orbital eccentricity defined in terms of the pericenter and apocenter distances as $e = (r_\mathrm{apo} - r_\mathrm{peri})/(r_\mathrm{apo} + r_\mathrm{peri})$. The adopted value of $e$ therefore sets $r_\mathrm{peri}$. The typical values we obtain for $\delta v_t$ range from $\sim 4-24$\kms. Note that this corresponds to an absolute difference in velocity of  $<10\%$ between the GC and DG  relative to the DG's initial orbital velocity with respect to the Galactic center. We test two scenarios: one in which $\delta v_t$ is positive such that the GC orbits the DG prograde  relative to the DG's orbit around the Milky Way and another in which $\delta v_t < 0$ (the ``retrograde orbit''). All the GC streams are evolved for $\sim 3$~Gyr.

In this work we have explored a limited number of initial conditions for the relative orbit of the GC around its parent since our primary objective is to determine if a single unified scenario {\it can} produce most or all the morphological/kinematic features observed in GD-1. We defer a more thorough exploration to a future work.

\section{Quantifying Stream Morphology and Kinematics}
\label{sec:methods_quantifying_stream_properties}

Following \cite{Malhan:2021, Malhan:2022}  we compute various stream properties (or stream heating metrics) such as physical width, velocity dispersion, and angular momentum dispersion. We also quantify the definition of a ``gap'' and measure the number of gaps in each stream. We use these metrics to quantify the effects of varying various simulation parameters such as the mass and $\gamma$ of the parent DG's DM halo, as well as the relative orbit of the GC and the DG. We  now describe how we compute these  metrics.

It is standard practice to transform the coordinates of stream stars from  e.g., equatorial coordinates (RA, Dec) to a stream-specific great-circle coordinate system ($\phi_1,\phi_2$) such that the stream track lies along $\phi_1$, with $\phi_2$ perpendicular to the track. We first transform the simulated streams from galactocentric coordinates to equatorial coordinates with Astropy \citep{Astropy:2022} and then use the \cite{Koposov:2010} coordinate transform as implemented in the Gala package \citep{Price-Whelan:2017} to transform to the GD-1 coordinate system (we refer hereafter to such coordinates as $\phi_1, \phi_2$). This transformation allows the stream to appear roughly horizontal from the {\em heliocentric view point}. The transformation also gives the distance to each stream star ($d$) as well as a line-of-sight velocity $v_{\rm los}$, and proper-motions $\mu_{\phi_1}, \mu_{\phi_2}$. Velocities were corrected for solar reflex motion by subtracting the full solar velocity vector ($U_\odot, V_\odot+v_{LSR}, W_\odot$), thereby expressing them in the Galactic Standard of Rest (GSR) frame. These coordinates are used for computing gaps, the physical and angular stream width, three components of velocity dispersion, and angular momentum dispersion.

\subsection{Stream Transverse Width \label{sec:transverse_width}}

We define the transverse width as the dispersion in $\phi_2$. We first identify the primary component of each simulated stream using a one-dimensional kernel density estimator (KDE) on the particle-density distribution along the stream longitude $\phi_1$. We develop a histogram with $1^\circ$-wide bins and smooth the counts with a Gaussian kernel of standard deviation $2^\circ$. We initially select bins whose smoothed densities are at least $5\%$ of the maximum smoothed density. To prevent a short and underdense region from splitting the stream into multiple components, we connect selected regions within $10^\circ$. We then select the
connected component containing the global density maximum. All particles within the outer longitude boundaries of this component are retained. The particles retained after this calculation are the representative stream stars for each individual stream measurement reported below.

We characterize the projected transverse width of each
stream using the physical offsets of its particles from a fitted central track. After applying the selection described above, we fit the angular positions with a second-order polynomial,
\begin{equation}
    \phi_{2,\mathrm{track}}(\phi_1)
    =
    a\,\phi_1^2+b\,\phi_1+c,
    \label{eq:transverse_track}
\end{equation}
using unweighted least squares. This  detrending fit is performed on the individual particle positions enabling us to  more easily determine the dispersion of the stream.

For each retained particle, we calculate its angular
residual at the same stream longitude,
\begin{equation}
    \Delta\phi_{2,i}
    =
    \phi_{2,i}
    -
    \phi_{2,\mathrm{track}}(\phi_{1,i}).
    \label{eq:transverse_angular_residual}
\end{equation}
We then define a projected transverse offset in the
$\phi_2$ direction using the particle's heliocentric
distance:
\begin{equation}
    \Delta y_{i,\mathrm{pc}}
    =
    D_{i,\mathrm{pc}}\tan(\Delta\phi_{2,i})
    \simeq
    D_{i,\mathrm{pc}}\Delta\phi_{2,i},
    \label{eq:transverse_physical_residual}
\end{equation}
where $D_{i,\mathrm{pc}}$ is the distance to each particle in heliocentric coordinates. 

We define the global transverse width as the standard
deviation of these physical offsets,
\begin{equation}
    \sigma_{h\perp}
    =
    \left[
        \frac{1}{N}
        \sum_{i=1}^{N}
        \left(
            \Delta y_{i,\mathrm{pc}}
            -
            \overline{\Delta y}_{\mathrm{pc}}
        \right)^2
    \right]^{1/2},
    \label{eq:transverse_width}
\end{equation}
where $N$ is the number of particles entering the
measurement and $\overline{\Delta y}_{\mathrm{pc}}$ is
their mean offset. 

\subsection{Velocity Dispersions}
\label{sec:vel_dispersion}

We compute the tangential velocity component along the stream direction using,
\begin{equation}
v_{\phi_{1,i}} = \mu_{\phi_{1,i}}\cos(\phi_{2,i})\,D_i,
\end{equation}
where $\mu_{\phi_{1,i}}$ is the proper motion along $\phi_1$ 
of each stream star and $D_i$ is the distance to the star. Similarly, we compute the tangential velocity perpendicular to the stream ($v_{\phi_{2, i}}$) for each stream star using the proper-motion $\mu_{\phi_{2,i}}$.  

To measure the intrinsic velocity dispersion of the stream, we first remove the  large-scale kinematic trend by fitting an adaptive univariate spline to each component of the stream velocity as a function of stream longitude. Unlike the polynomial fit detrending used for $\phi_{2,{\rm track}}(\phi_1)$ we use univariate splines since the velocity (and angular momentum) tracks are not well described by 2nd order polynomials. Details of the fitting and the computation of the  residual dispersion for each velocity component are given in Appendix~\ref{app:spline_fit}.

\subsection{Angular Momentum \texorpdfstring{$L_z$}{Lz}}

\begin{figure}[t!]
    \includegraphics[width=\linewidth]{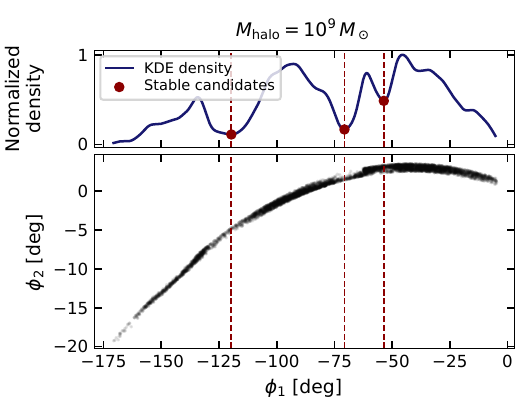}
    \caption{Illustration of how the kernel density estimator is used to determine the number of gaps for a stream simulation with an initial DG halo mass of $M_{\rm halo}=10^9\,M_\odot$ The upper panel shows the normalized KDE density along $\phi_1$. Red markers identify stable gap candidates, with vertical dashed lines marking their angular positions in both panels. The lower panel shows the stream particles in the $(\phi_1,\phi_2)$ plane. The parameters used to develop this KDE are used for all of the other streams when calculating their gaps.}
    \label{fig:KDE}
\end{figure}

We calculate the Galactocentric specific $z$-component of the angular momentum ($L_z$) for each stream  particle. To calculate the dispersion ($\sigma_{L_z}$) we use the same criteria for median-binning, weighted cubic-spline fitting, and residual dispersion procedure described in Appendix~\ref{app:spline_fit}. The smoothing parameter, boundary margin, and minimum uncertainty floor is also unchanged in this calculation.

\subsection{Finding Gaps with a Kernel Density Estimator \label{sec:gaps}}

We estimate the longitudinal density of each stream using a one-dimensional Gaussian kernel density estimator (KDE), implemented with \texttt{scipy.stats.gaussian\_kde}. We select particles within the longitude range covered by the fitted stream track and satisfying
\begin{equation}
|\Delta\phi_{2,i}|
=
|\phi_{2,i}-\phi_{2,\mathrm{fit}}(\phi_{1,i})|
\leq 0.5^\circ,
\end{equation}
where $\phi_{2,\mathrm{fit}}$ is obtained by interpolating the fitted track. We then trim $5\%$ of the selected sample's longitude span from each end to reduce the sensitivity to noise near the boundaries.

We adopt a Gaussian kernel and a fixed bandwidth corresponding to a standard deviation of $h=2^\circ$ to evaluate the KDE, $\rho(\phi_1)$, on 1000 uniformly spaced points along $\phi_1$. The KDE integrates to unity; we then rescale it by its peak value on this grid, $\tilde\rho(\phi_1)=\rho(\phi_1)/\max(\rho)$, so that $\tilde\rho$ peaks at 1 and gap depths can be expressed as fractions of the peak density. Candidate gaps are local minima of $\tilde\rho$, which we find using \texttt{scipy.signal.find\_peaks}. 
While the distinction between a ``gap'' and an underdensity in the stream is somewhat fluid, to identify candidate gaps we adopt a prominence threshold of 0.1 in $\tilde\rho$ (i.e.\ a dip of at least $10\%$ of the peak density), a width of at least $1^\circ$ measured at half-prominence, and a minimum separation of $8^\circ$. We additionally require each candidate to lie at least $8^\circ$ from both grid boundaries and to have at least 25 particles on each side within longitude offsets of $3^\circ$--$15^\circ$ from the minimum.

We assess the stability of the candidate gaps using 500 bootstrap realizations. We resample the full set of particles with replacement and recompute the Gaussian KDE using the same bandwidth and evaluation grid, normalize it by its own maximum, and apply the same gap-selection criteria. A candidate identified in the original sample is considered recovered when a qualifying bootstrap minimum lies within $4^\circ$ of its original position. We retain candidates recovered in at least $60\%$ of the valid KDE estimates and define the stream's gap count as the number of retained candidates. The reported gap positions are those measured from the original sample. In Figure \ref{fig:KDE} we show an example of the results of our gap finder; stable gaps are labeled in red. 

\begin{figure*}[t!]
  \centering   
  \includegraphics[width=0.975\linewidth]{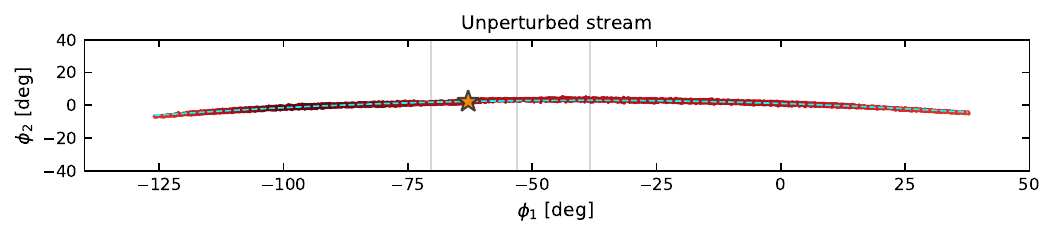}
  \vspace{-0.2cm}
  \includegraphics{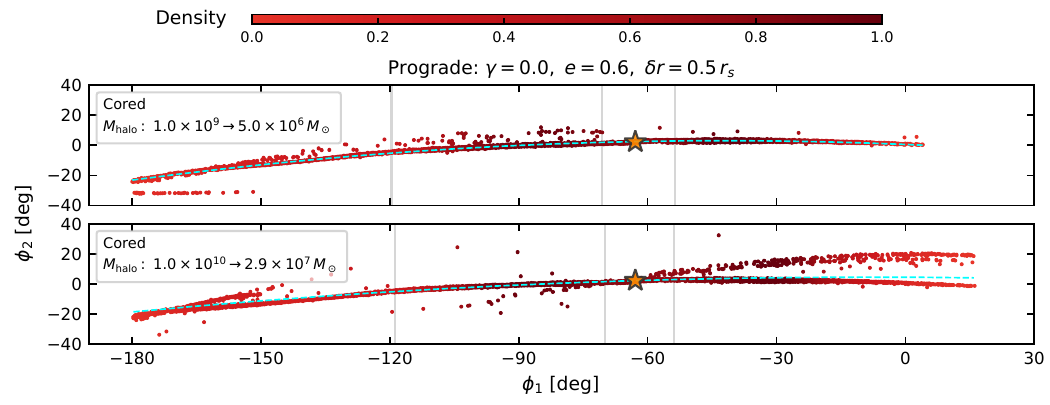}
  
  \includegraphics{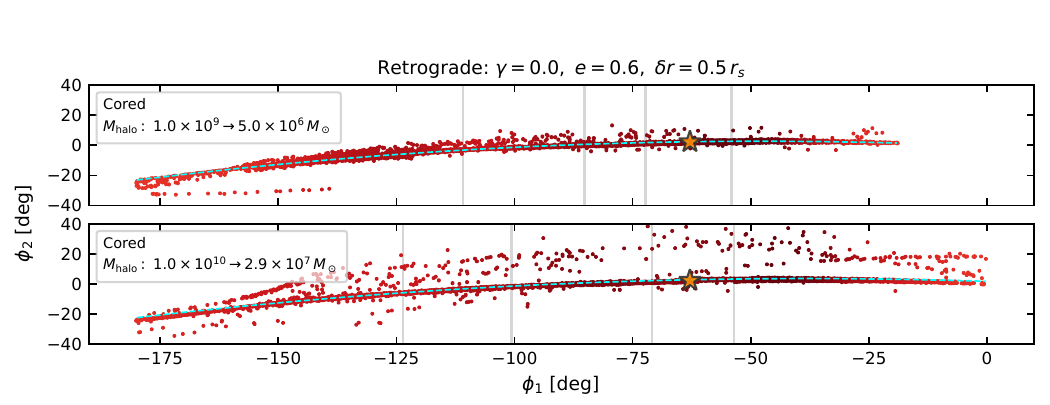}
  \caption{Examples of simulated stellar streams (at the end of their 3 Gyr evolution) in $\phi_1$ vs $\phi_2$ coordinates. The progenitor GCs were initially located at $\delta r/r_s =0.5$ from the center of their host DG with relative velocities between the GC and DG $\pm\delta v_t$ (prograde, retrograde). The DGs had cored DM halos  with initial masses $10^9 M_{\odot}$ (top) and $10^{10} M_{\odot}$ (bottom). The final masses of the DM halos appear after $\rightarrow$ in legends. The stream density along $\phi_1$ is normalized and color-coded by density, with lighter shades indicating higher densities. The progenitor GC  is marked by a star, vertical gray bands indicate the locations of the KDE-detected gaps and the dashed light blue line shows the polynomial fit to the stream used in the KDE gap finding algorithm. All streams are traveling in the $-\phi_1$ direction. All streams in cored halos (independent of DG halo mass) develop spurs. Top most panel shows an unperturbed stream with three gaps detected.
  }
  \label{fig:cored_streams_final_visual}
\end{figure*}

\section{Results}
\label{sec:results}

\begin{figure*}[t!]
  \centering

  \includegraphics[width=\textwidth]{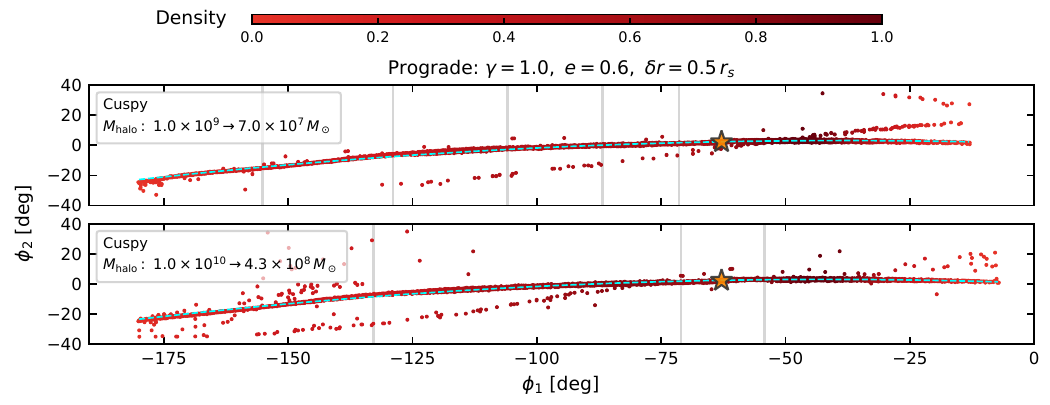}
 
  \includegraphics[width=\textwidth]{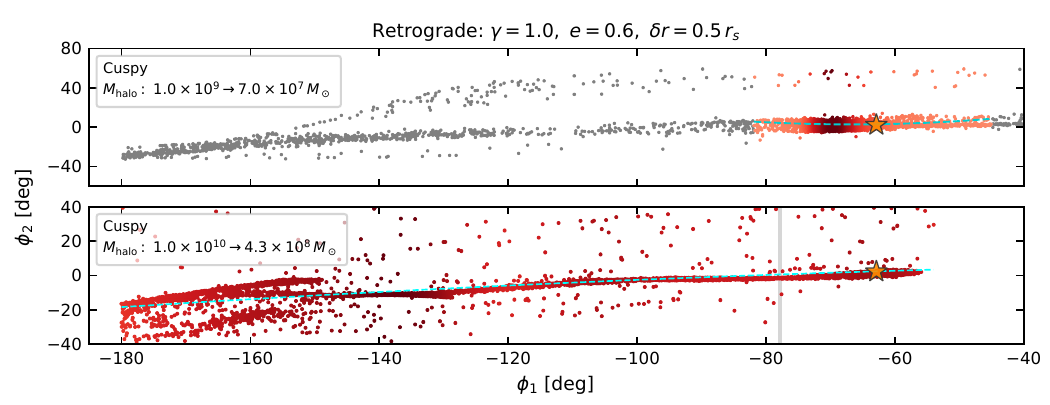}
  \caption{Same as Figure \ref{fig:cored_streams_final_visual} but for cuspy halos. In the top panel, red points mark stars retained within the connected longitude interval containing the peak of the smoothed $\phi_1$ density, defined using a 5\% peak threshold and bridging gaps $\leq 10^\circ$; excluded stars are shown in gray. For this $10^9\,M_\odot$ halo, the threshold is approximately $16$ stars deg$^{-1}$. The retained stream is therefore shorter because its lower-density outskirts fall below this threshold. This stream extends further along the $+x$-axis.}
  \label{fig:cuspy_streams_final_visual}
\end{figure*}

In this section we present results of our analysis of stream properties including number of gaps,  transverse physical width ($\sigma_{h_\perp}$), velocity dispersions ($\sigma_{v_{\phi_1}}, \sigma_{v_{\phi_2}}, \sigma_{v_{\rm gsr}}$), and angular momentum dispersion ($\sigma_{L_z}$).  These quantities are measured for all streams and their dependence on the mass of the parent DG for both cored and cuspy halos is used to assess how the DG perturbs the stream during its evolution. We also examine the differences arising from the relative initial position and orbital direction of the GC with respect to the  DG's center. We show the results for streams in DG halos with 10 different masses evenly spaced in log space in the range $10^9-10^{10}M_{\odot}$.

\subsection{Forming Spurs and Gaps}
\label{subsec:final_streams}

We now assess whether tidal interactions between the parent DG and its GC  can produce spurs and gaps resembling those seen in the GD-1 stream. For reference, the observed spur in the GD-1 stream originates near $(\phi_1,\phi_2)\approx(-33^\circ,1^\circ)$, lies above the stream (positive $\phi_2$), and points toward positive $\phi_1$. There is also a distinct gap at the base of the spur \citep{PriceWhelan2018GD1}. Our  simulated streams move toward negative $\phi_1$, as GD-1 does, but since our models are not tuned to fit GD-1 data, their spurs and gaps need not coincide with those in real stream.

In Figure \ref{fig:cored_streams_final_visual}, we show example streams (in $\phi_1, \phi_2$ coordinates) initialized in a cored DG as they appear at the present time. The top panel shows, for reference, an in-situ (unperturbed) GC stream starting from the same initial conditions as all the other streams. The in-situ stream shows 3 gaps but no spur or other features. 
The middle (bottom) panels shows two GC streams initialized  on prograde (retrograde) orbits relative to the DG's orbit about the Galactic center. The DG halos had initial masses of $10^9M_{\odot}$ (upper subpanel) and $10^{10}M_{\odot}$ (lower subpanel). The track of the primary thin component of each stream is overplotted as a light blue dashed curve.

In contrast to the in-situ stream (top panel), all the ex-situ cored streams (middle and bottom panels) show spurs clearly demonstrating the impact of the parent DG on the stream.  

{GC streams evolved in cuspy DG halos (Figure \ref{fig:cuspy_streams_final_visual}) also develop spurs  displaced in $\phi_2$ and with a similar  orientation in $\phi_1$. In addition for GCs initialized  on {\em retrograde orbits} in more massive DM halos (bottom-most subpanel of Fig.~\ref{fig:cuspy_streams_final_visual}) we observe the presence of what could be a cocoon structure.  A prominent spur is present at $\phi_1 \approx -160^\circ$ and the cocoon surrounds the thin stream component across most of its longitude.  For the retrograde stream in the $10^9$\msun\ halo only the shorter colored section of the stream is retained after our $\phi_2$ cuts where implemented (see Section \ref{sec:transverse_width}) but the gray points do show an extended spur like feature. 

\begin{figure*}[t!]
  \centering
    \includegraphics[width=\textwidth]{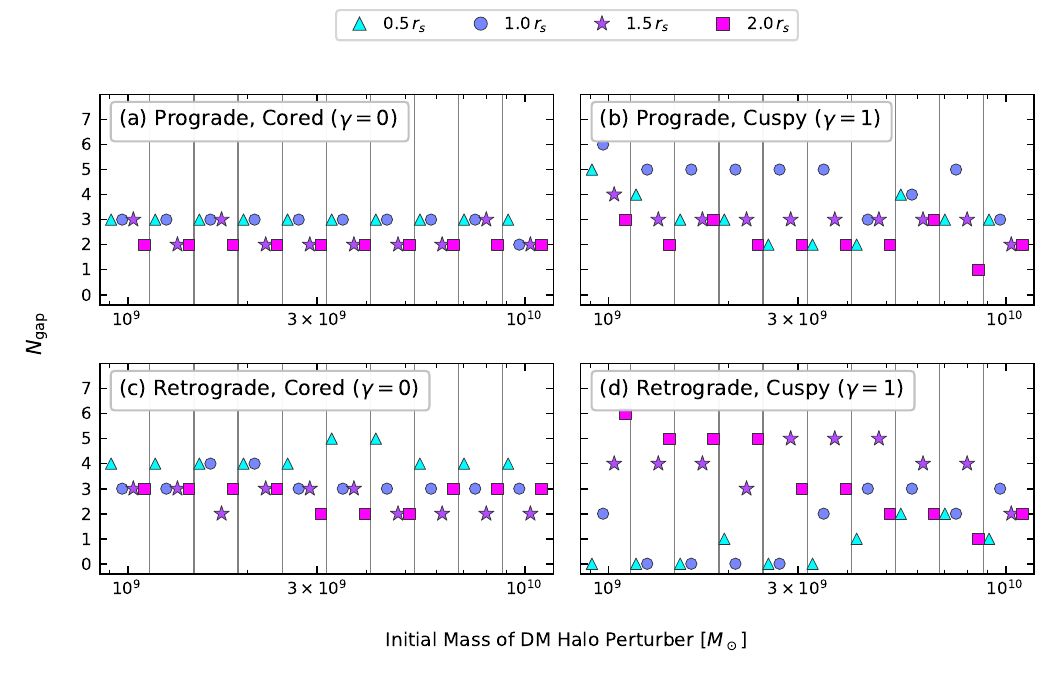}
  \caption{Number of gaps as a function of the initial mass of the parent DG's halo. Each marker represents a different initial location of the GC ($r_{GC}$) with respect to the DG center. Light blue triangle markers represent streams initialized at $\delta r=0.5r_s$, darker blue circle $\delta r=1.0r_s$, purple star $\delta r=1.5r_s$, and pink squares $\delta r=2.0r_s$. Left (right) panels show streams that originated in a cored (cuspy) DM halo. Top (bottom) panels show streams developed from the DM halo and GC on a prograde (retrograde) relative orbit. A small offset between markers is added in the horizontal direction to enhance visibility. Gray lines are added to guide the eye in distinguishing the different initial masses of the parent DG halo. There is no clear correlation between the number of gaps calculated and the initial halo mass of the DG.}
  \label{fig:gaps_count}
\end{figure*}

All streams in Figure~\ref{fig:cored_streams_final_visual} also show two gaps on either side of the progenitor roughly uniformly spaced  from it (marked by vertical gray lines). These gaps are likely due to epicyclic overdensities, which have been shown to result from stars slowing down in their epicyclic motion  \citep[][]{Kupper:2010}. We measured the widths and separation of the two  gaps detected on either side of the progenitor for the unperturbed stream and compared these to gaps in our ex-situ stream simulations. In both the unperturbed in-situ stream and most (but not all) ex-situ streams we find two roughly evenly spaced gaps on either side of the progenitor with mean width of $\sim 16^\circ$ suggesting they are all of epicyclic origin. If these gaps were produced by perturbations from the parent DG, their size and location would be expected to vary with $M_\mathrm{halo}$.  

Overall, there is less regularity in the spacing of gaps and more gaps are seen in most (though not all) of our ex-situ streams. In particular for a cuspy halo with the GC launched on a retrograde orbit tidal perturbations from the DG may also erase/blurr all gaps especially those in GCs launched at $\delta r \leq r_s$ (see Fig~\ref{fig:gaps_count}~bottom right). This suggests that especially for a cuspy parent DG, tidal interactions  might produce or enhance some of the gaps especially those at the ends of the stream (far away from the GC-progenitor).  The widths of the most distant gaps (from the progenitor) in ex-situ streams vary significantly, up to $\sim 49^\circ$.

To quantify the effect of the parent DG on the creation of gaps we plot the number of gaps as a function of $M_\mathrm{halo}$ in Figure \ref{fig:gaps_count} for cored (left panels) and cuspy (right panels) parent DGs, different markers with their respective colors correspond to the initial location of the GC with respect to the DG. The number of gaps vary between 1 to 6 for GCs launched prograde and from 0 to 6 for those launched retrograde. There is almost no dependence on DG mass for both cored and cuspy DM halos. Although not shown we found little dependence of the number of gaps on orbital eccentricity.

\begin{figure*}[t]
  \centering
  \includegraphics[width=\textwidth]{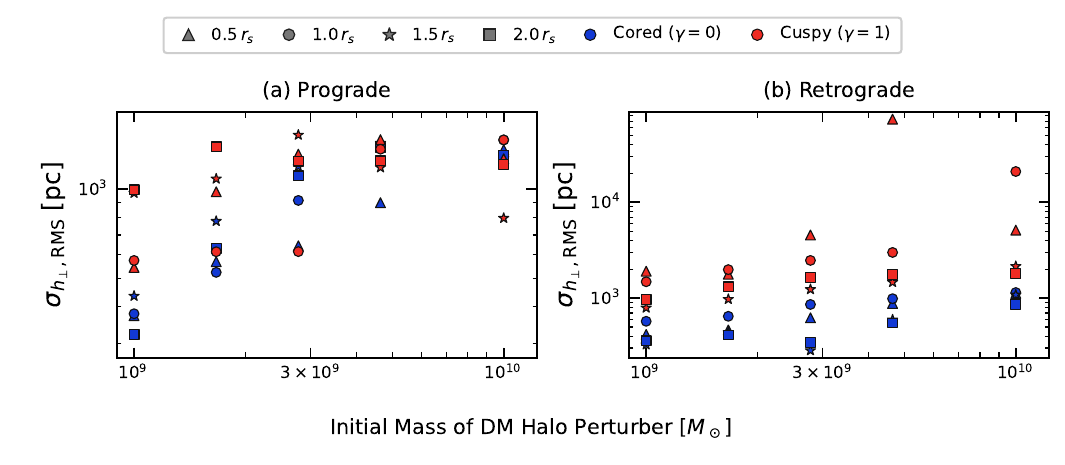}
  \caption{Transverse physical width of streams versus the initial $M_\mathrm{halo}$ for GCs launched with prograde (left) and retrograde (right) relative velocities for both cored (blue) and cuspy (red) halos. As expected, larger initial DM halo masses result in thicker streams \citep{Malhan:2021}. Marker shapes are the same as those in Figure \ref{fig:gaps_count}. Note that the y-axis scale of the left and right panels are different.}
  \label{fig:transverse_physical_width}
\end{figure*}
In summary our simulations show that parent DGs, either cored or cuspy, can produce GC streams with a spur and several gaps. While the number of gaps depends very weakly on parent DG halo mass and appear even in the absence of a perturber, a spur does not form in the absence of an external perturber (see Fig~\ref{fig:cored_streams_final_visual}~(top) and \cite{Bonaca:2019}). Thus our simulations clearly show that if the parent DG of the progenitor GC that produced the GD-1 stream was on a similar orbit in the past $\sim 3$~Gyr it could have produced the spur. Not all gaps observed in the GD-1 stream may be due to a perturber, rather several are due to epicyclic motions as previously proposed by \citet{Ibata:2020}.

\subsection{Transverse Stream Thickness}

We now  quantify how the transverse thickness of the streams $\sigma_{h\perp}$ depend on various parameters. Figure \ref{fig:transverse_physical_width} shows how the transverse physical width $\sigma_{h\perp}$ changes with $M_\mathrm{halo}$, for all initial displacements $\delta r$ between the GC and its parent DG. For GCs launched on prograde (left) and retrograde (right) relative orbits we see similar behavior: the transverse physical width increases as the initial mass of the parent DG increases, but cuspy halos (red markers) generally (though not always) cause greater increases in physical width than cored halos of the same mass. The transverse physical width ($\sigma_{h\perp}$) can exceed $1$ kpc in the prograde case and $10$ kpc in the retrograde case. We caution that our predicted RMS stream widths may be overestimated since we do not account for observational conditions.

\begin{figure*}
  \centering
  \includegraphics[width=\textwidth]{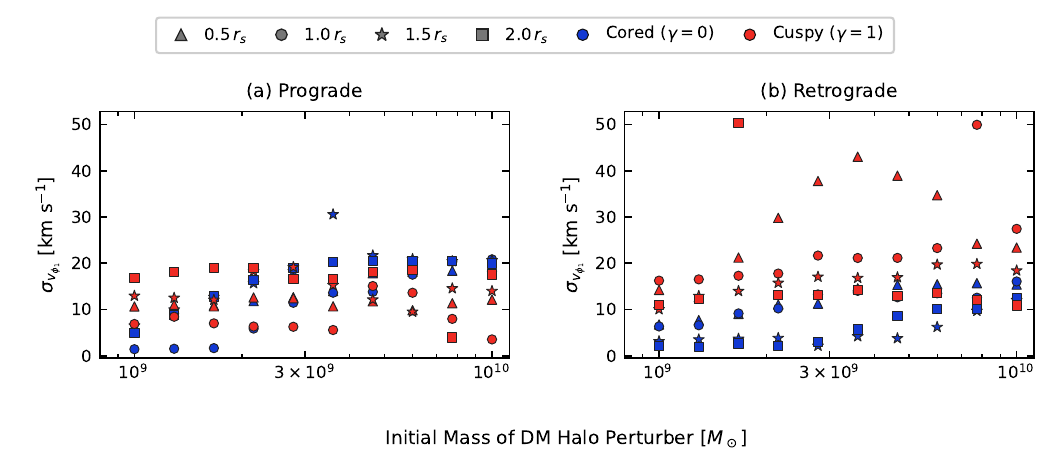}
  \includegraphics[width=\textwidth]{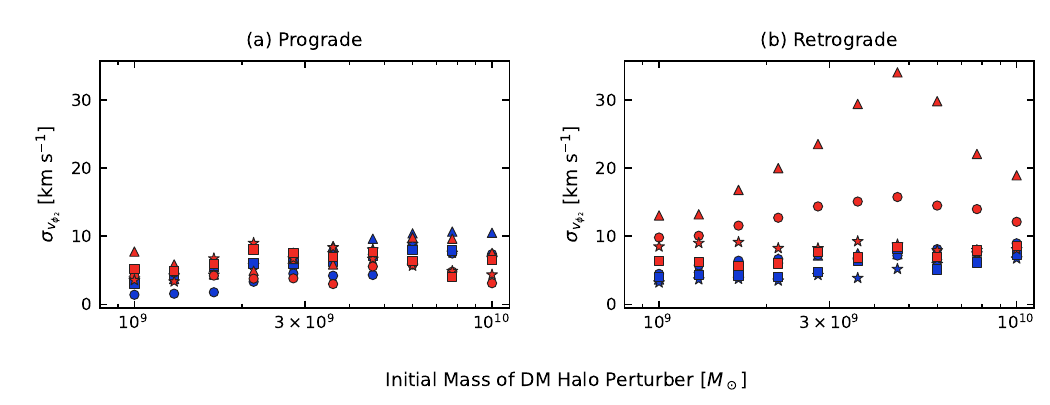}
  
  \caption{Tangential velocity dispersions along (top) and perpendicular (bottom) to the streams  for GCs on prograde (left column) and retrograde (right column) relative orbits. Marker colors and labels are the same as in Figure \ref{fig:transverse_physical_width}. Across all $r_{GC}$ our cuspy retrograde streams show the largest increase in velocity dispersion.
  }
  \label{fig:tangential_vel}
\end{figure*}

\subsection{Velocity Dispersions}
We measure the velocity dispersions both along ($\sigma_{v_{\phi_1}}$) and perpendicular ($\sigma_{v_{\phi_2}}$) to the streams using the methodology described in Section~\ref{sec:vel_dispersion} and Appendix~\ref{app:spline_fit}. In Figure \ref{fig:tangential_vel} we show that there is an increase in both $\sigma_{v_{\phi_1}}$ and $\sigma_{v_{\phi_2}}$ as $M_\mathrm{halo}$ increases for retrograde cuspy streams.

It is quite striking that the streams launched on prograde relative orbits (left two panels of Fig.~\ref{fig:tangential_vel}) in both cored and cuspy DGs show almost no dependence of tangential velocity dispersions on parent halo mass $M_\mathrm{halo}$ with $1.4\ \mathrm{km\,s^{-1}}\lesssim \sigma_{v\phi_1} \lesssim 31\ \mathrm{km\,s^{-1}}$ and 
$1.4\ \mathrm{km\,s^{-1}}\lesssim \sigma_{v\phi_2} \lesssim 11\ \mathrm{km\,s^{-1}}$. In contrast, the streams originating from cuspy and retrograde relative orbits (right two panels of Fig.~\ref{fig:tangential_vel}) show significantly greater dependence of tangential velocity dispersion on $M_\mathrm{halo}$ as well as significantly larger overall velocity dispersion values with $2\ \mathrm{km\,s^{-1}}\lesssim \sigma_{v\phi_1} \lesssim 50\ \mathrm{km\,s^{-1}}$ and
$3\ \mathrm{km\,s^{-1}}\lesssim \sigma_{v\phi_2} \lesssim 34\ \mathrm{km\,s^{-1}}$. Overall it appears that the GCs initially orbiting retrograde in a cuspy DG get significantly more heated in the tangential direction than they do in a halo initialized on a prograde relative orbit. 

\begin{figure*}[t!]
  \centering
  \includegraphics[width=\textwidth]{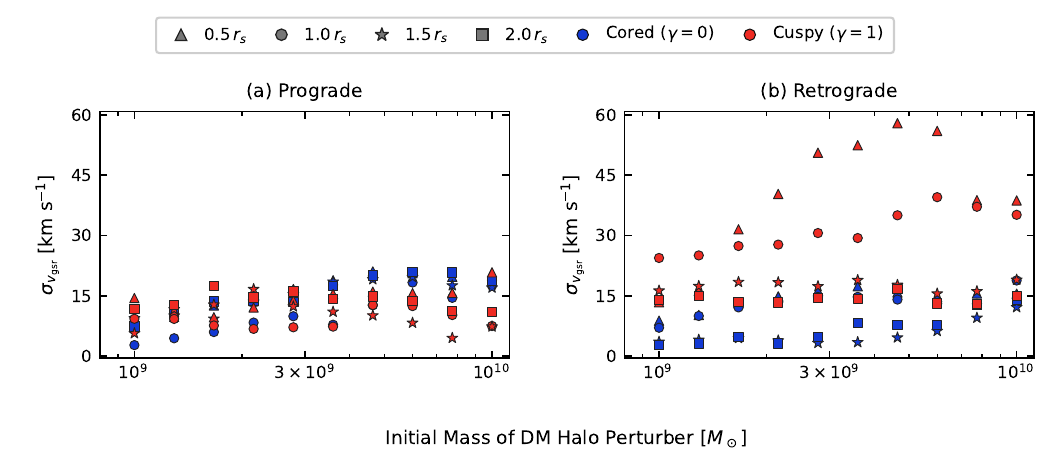}

  \caption{Radial velocity dispersions for prograde (left) and retrograde (right) streams. Marker colors and labels are the same as in Figure \ref{fig:transverse_physical_width}. Overall retrograde cuspy streams show larger $v_{\rm gsr}$ dispersion across the mass range. 
   }
  \label{fig:rad_sigma}
\end{figure*}
The radial velocity dispersions of the streams increase with $M_\mathrm{halo}$ for both cored and prograde/retrograde and cuspy retrograde scenarios  (see Figure \ref{fig:rad_sigma}). Across all $r_{GC}$ the GSR velocity dispersion of our prograde streams born in cuspy perturbers reach up to $\sim 21\ \mathrm{km\,s^{-1}}$ in comparison to their retrograde counterparts with dispersions up to $\sim58\ \mathrm{km\,s^{-1}}$.

\subsection{$L_z$ of Streams}
We use the dispersion $\sigma_{L_z}$ of the $z$ component in angular momentum as a measure of stream  heating \citep[e.g.,][]{Ibata:2002Substructure,Malhan:2021}. The dispersion is measured relative to the trend in $L_z(\phi_1)$ and is computed in a similar manner to that used to compute the velocity dispersions (see Appendix~\ref{app:spline_fit}.)

Unlike $\sigma_{h\perp}$, $\sigma_{v_{\phi_1}}, \sigma_{v_{\phi_2}}, \sigma_{v_{\rm gsr}}$, which are components of the dispersion in position and velocity and are therefore dependent on the specific frame of reference in which they are measured, $L_z$ is always defined in the galactocentric reference frame. Furthermore, $L_z$ is an integral of motion in an axisymmetric potential and is almost constant for all stars in an unperturbed in-situ stream. We measure $L_z$ of our streams and use it to compute the dispersion in this quantity along each stream ($\sigma_{L_z}$).

In Figure \ref{fig:L_Z_dispersion} we show  $\sigma_{L_z}$  as a function of $M_\mathrm{halo}$. In cuspy halos, streams from prograde GCs  have $60\lesssim\sigma_{L_z}\lesssim 236 \, \mathrm{kpc\ km \,s^{-1}}$ while retrograde streams have $96\lesssim\sigma_{L_z}\lesssim 485 \, \mathrm{kpc\ km \,s^{-1}}$, indicating that overall the retrograde initial conditions result in greater heating. For cored halos there is little dependence on halo mass or on whether the GC orbits prograde or retrograde with $33\lesssim\sigma_{L_z}\lesssim 211 \, \mathrm{kpc\ km \,s^{-1}}$. There is also a tendency for GCs with the smallest initial separations (triangles) to be more significantly heated than GCs with larger initial separations (squares), especially for cuspy DGs with the retrograde configuration. This is expected since smaller separations result in large tidal perturbations on the GC and its stream.

\begin{figure*}[t!]
  \centering

  \includegraphics[width=\textwidth]{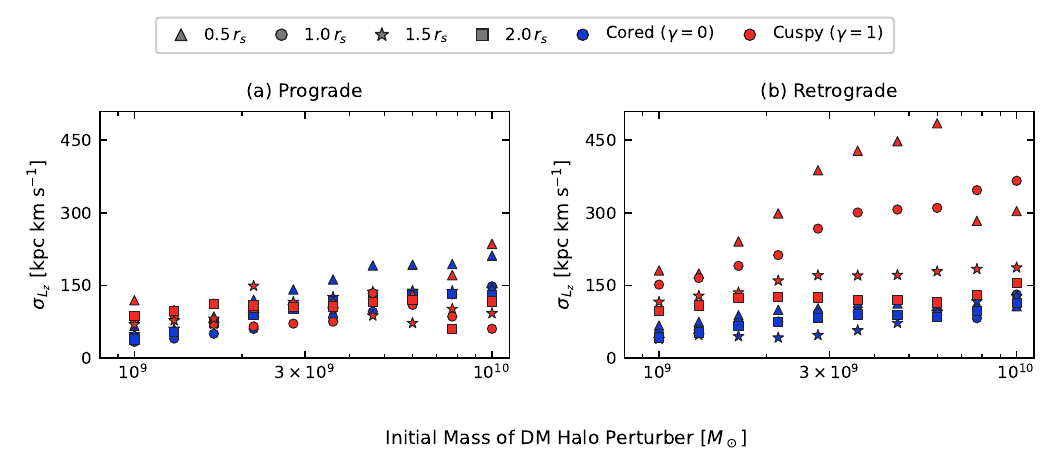}

  \caption{Angular momentum dispersion for prograde (left) and retrograde (right) streams. Marker colors and labels are the same as in Figure \ref{fig:transverse_physical_width}. As in previous diagnostics, the cuspy models exhibit a pronounced increase in angular momentum dispersion signifying greater heating. In the retrograde configuration, the dispersion exceeds $400\  \mathrm{kpc\ km\,s^{-1}}$ at the high-mass end. 
  }
  \label{fig:L_Z_dispersion}
\end{figure*}

\begin{figure*}
    \centering
    \includegraphics[width=\textwidth]{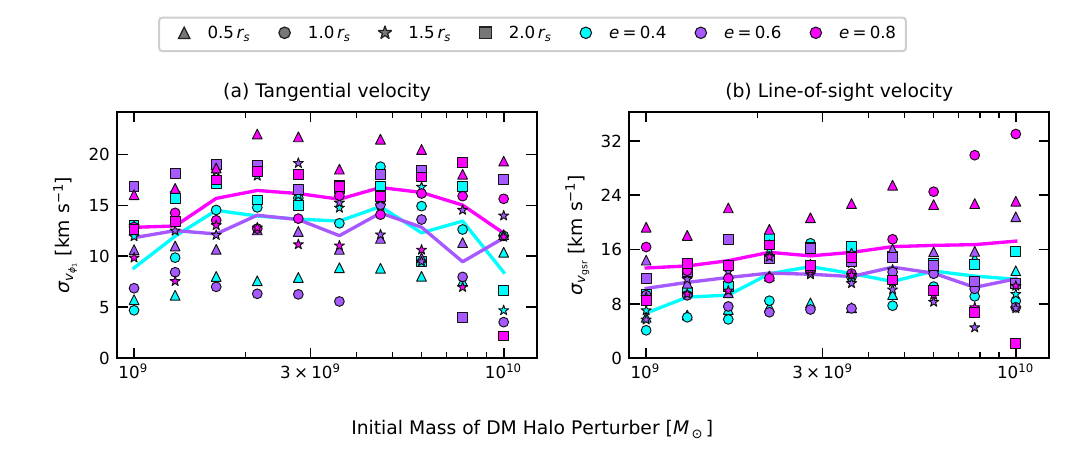}
    \caption{Tangential velocity dispersion along the stream, $\sigma_{v_{\phi_1}}$ (a), and line of sight velocity dispersion, $\sigma_{v_{\mathrm{gsr}}}$ (b), for prograde cuspy streams as a function of the initial DM halo perturber mass, similar to Figures \ref{fig:tangential_vel} \& \ref{fig:rad_sigma}. Colors indicate orbital eccentricities of $e=0.4$ (light blue), $0.6$ (purple), and $0.8$ (pink). Triangles, circles, stars, and squares denote initial GC orbital radii of $0.5r_s$, $1.0r_s$, $1.5r_s$, and $2.0r_s$, respectively, where $r_s$ is the halo scale radius. There is a weak tendency for streams with $e=0.8$ to have larger velocity dispersions.}
    \label{fig:diff_eccentricities}
\end{figure*}

\subsection{Dependence on orbital eccentricity} \label{sec:eccentricity}

We investigate how the velocity dispersions of the resulting streams depend on the initial eccentricity of the GC's orbit within its parent DG. In addition to the fiducial models with $e=0.6$ considered in the preceding sections, we simulate GC orbits with $e=0.4$ and $e=0.8$. Figure~\ref{fig:diff_eccentricities} compares the resulting tangential ($\sigma_{v_{\phi_1}}$) and line-of-sight ($\sigma_{v_{\rm gsr}}$) velocity dispersions for GCs on prograde orbits in cuspy DG halos.

Overall, the dependence on eccentricity is relatively weak. The most eccentric orbits ($e=0.8$) generally produce somewhat larger velocity dispersions, particularly for the more massive DG halos, while the results for $e=0.4$ and $e=0.6$ are broadly similar. The trend is somewhat more apparent in $\sigma_{v_{\rm gsr}}$ than in $\sigma_{v_{\phi_1}}$, although there is considerable scatter among models with different initial GC orbital radii. The modest increase in velocity dispersion with eccentricity can be understood from the smaller pericentric distances reached by more eccentric GC orbits. Since the initial apocenters are held fixed at $0.5$, $1.0$, $1.5$, and $2.0,r_s$, increasing the eccentricity causes the GCs to penetrate deeper into the DG potential, where they experience stronger tidal forces, particularly in cuspy halos. Nevertheless, the relatively small differences in the resulting velocity dispersions indicate that orbital eccentricity plays a secondary role in determining the kinematic heating of the streams. We find a similarly weak dependence on eccentricity for prograde GC orbits in cored DG halos (not shown).

{\subsection{Why GCs on Retrograde Orbits Produce Thicker and Hotter Streams}
\begin{figure*}
    \centering
    \includegraphics[width=\textwidth]{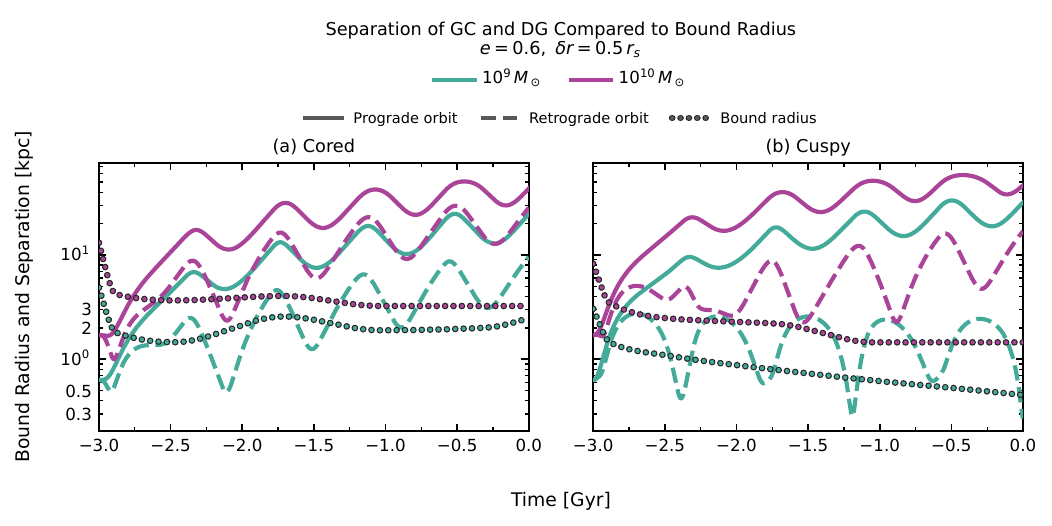}
    \caption{Evolution of the separation between the GC and its parent DG for cored (a) and cuspy (b) DG DM halos. Teal (purple) curves correspond to an initial halo mass of $10^9\,M_\odot$ ($10^{10}\,M_\odot$). Solid (dashed) curves show prograde (retrograde) GC orbits. The dotted curves show the bound radii of the parent DG halos, in the color of the corresponding initial halo mass. Retrograde configurations generally maintain smaller GC--DG separations than their prograde counterparts, with the smallest separations occurring in the retrograde $10^9\,M_\odot$ cuspy model.}
    \label{fig:gc-dg-separation}
\end{figure*}}

We have shown that GCs on initially retrograde orbits produce broader tidal streams (larger $\sigma_{h\perp}$; Fig.~\ref{fig:transverse_physical_width}) with higher velocity dispersions (Figs.~\ref{fig:tangential_vel} and \ref{fig:rad_sigma}) than GCs on prograde orbits. We argue that the primary reason for this difference is that retrograde GCs are more resistant to tidal stripping from their parent DGs, allowing stars escaping from the clusters to experience the DG's gravitational perturbations for longer durations. These perturbations can increase the spread in the positions and velocities of the escaping stars, producing broader and kinematically hotter streams once the stars are stripped from the DG.

The greater resistance of retrograde orbits in a satellite to tidal stripping has been recognized since the work of \citet{Toomre:1972} and \citet{Keenan:1975}. \citet{Read:2006} provided an analytical explanation, supported by numerical simulations, showing that stars on prograde orbits within a satellite are stripped more readily than those on radial orbits which in turn are stripped more easily than retrograde orbits. This difference arises because in the rotating frame of the satellite's orbit, the Coriolis acceleration acts against the tidal acceleration for retrograde orbits  while the opposite is true  for prograde orbits. Radial orbits experience no fictitious accelerations and the standard (internal velocity independent) tidal radius calculation technically only applies to such orbits. This causes objects on prograde orbits  in a satellite to be more easily stripped than those on retrograde orbits. The preferential stripping of prograde orbits has been also shown  to alter the internal velocity anisotropy of satellites and GCs \citep{Gajda:2016,Tiongco:2016}.

In our simulations, this mechanism implies that GCs on prograde orbits become separated from their parent DGs earlier, whereas retrograde GCs remain in the vicinity of the DG for longer.  

Figure~\ref{fig:gc-dg-separation} illustrates this behavior by comparing the separation between a GC and the center of its parent DG with the evolving half-mass radius of the gravitationally bound DG particles (dotted curves). We only show results for the lowest ($10^9\,M_\odot$) and highest ($10^{10}\,M_\odot$) initial DG masses, for both cored (a) and cuspy (b) halos. In both types of halo, GCs on initially prograde orbits rapidly reach separations of $\gtrsim 10$--$40$~kpc, well beyond the spatial extent of the surviving DGs, indicating that they have been stripped from their parent galaxies. In contrast, retrograde GCs generally remain much closer to their parent DGs. This difference is particularly striking for the $10^9\,M_\odot$ cuspy halo, where the retrograde GC repeatedly passes within the half-mass radius of the bound DG material throughout its evolution.

Interestingly, GCs in the lower-mass  DGs (cuspy and cored) remain in the vicinity of their parent galaxies longer than the GCs in the initially more massive DGs. As discussed previously, the $10^{10}\,M_\odot$ halos lose $>70$\% of their initial mass within the first 0.5~Gyr, because this mass lies outside the tidal radius imposed by the Milky Way. This rapid mass loss substantially reduces the gravitational influence of the DG and facilitates the early stripping of its GC, despite the larger initial halo mass.

Thus, the initial orbital orientation of a GC within its parent DG influences how long the GC and its escaping stars remain subject to the DG's gravitational potential. The prolonged interaction in retrograde configurations, particularly in cuspy halos where the GC can repeatedly penetrate the inner regions of the surviving DG, provides a natural explanation for the greater physical widths and velocity dispersions of their tidal streams. The contrasting evolution of prograde and retrograde configurations can also be seen in movies of two representative streams available on the Zenodo repository associated with this paper (see Data Availability).

\section{Discussion \& Conclusion}
\label{sec:discussion}

In this work we  studied the effects on an accreted GC  stream arising from tidal interactions with the DM halo of its parent DG. While this general mechanism has been studied previously \citep{Carlberg:2020, Malhan:2019_Cocoon, Malhan:2021, Malhan:2022} our objective in this work was to investigate whether specific features in the GD-1 tidal stream like the multiple gaps, spur, and cocoon could arise from such a scenario.  In particular we focused here on simulating the GC progenitor of GD-1 and its parent DG, assuming they were initially bound to each other on an orbit similar to that of the present day GD-1 stream. Our results show this mechanism to be a viable alternative to a more widely studied one to explain the spur and its nearest gap: an impact with a dark subhalo of mass $10^6-10^8$\msun\ that is $2-3\sigma$ more compact than predictions by the standard $\Lambda$CDM paradigm \citep{Bonaca:2019, Nibauer:2025, Zhang:2025}.

We presented a suite of particle spray simulations of the formation of ex-situ GC stellar streams on orbits similar to that of GD-1. All our streams were evolved for $\sim 3$~Gyr. We explored a range of masses ($10^9-10^{10}\msun$) and central density profiles (cuspy: $\gamma = 1$, and cored: $\gamma = 0$) for the parent DG's DM halo. We initialized the GC at a range of distances ($\delta r/r_s = 0.5, 1, 1.5, 2$) from the center of the parent DG and experimented with different orbital eccentricities and both prograde and retrograde relative orbits. 

Our main results are summarized as follows:
\begin{enumerate}
    \item  {\em Spur formation:} For all DG halo masses in the range we studied and for both cuspy and cored halos the GC streams developed  clear spur-like features (see Figs.~\ref{fig:cored_streams_final_visual}, ~\ref{fig:cuspy_streams_final_visual}).
    
    \item {\em Gap formation:} While all streams had gaps we found only a weak dependence of the number of gaps on the DG mass or on whether the GC's orbit within the DG was prograde or retrograde. The number of gaps range from 0 to 6, with cuspy halos producing a slightly larger number of gaps more consistently than cored halos (Fig.~\ref{fig:gaps_count}). Based on the roughly uniform separation and width of the gaps (Fig.~\ref{fig:KDE}) we infer that $\sim 2$ are of epicyclic origin \citep{Kupper:2010}.  More massive cuspy DM halos can induce somewhat stronger perturbations  at early times leading to the appearance of additional gaps in the older parts of the tidal tails.

    \item {\em Stream thickness:} The transverse width of the stream is dependent on the initial mass of the parent DM halo (Fig.~\ref{fig:transverse_physical_width}), consistent with the previous findings of \cite{Malhan:2021}.  Larger stream thickening occurs for a DG with  a cuspy halo and when the GC is on a retrograde relative orbit.
    
    \item {\em Velocity  and $L_z$ dispersions:} The tangential velocity dispersions ($\sigma_{v_{\phi_1},} \sigma_{v_{\phi_2},}$ Fig.~\ref{fig:tangential_vel}), radial velocity dispersion ($\sigma_{v_{\rm gsr}}$, Fig.~\ref{fig:rad_sigma}) as well as the dispersion in angular momentum ($\sigma_{L_z}$, Fig.~\ref{fig:L_Z_dispersion}) show a correlation with increasing DG halo mass. The correlation is substantially stronger for retrograde initial orbits in cuspy DM halos than for prograde initial orbits  or cored halos. All of these metrics reflect the stronger tidal heating resulting from a cuspy DM profile in the parent DG and the fact that GCs on retrograde orbits remain bound longer (and are therefore heated more) than those on prograde orbits. 

    \item {\em Dependence on eccentricity:}  GCs initialized on a more eccentric orbit ($e=0.8$) around its parent DG (Fig. \ref{fig:diff_eccentricities}) produce slightly hotter streams than GCs on less eccentric orbits ($e=0.4, e=0.6$). However the dependence on eccentricity is fairly weak with the lower eccentricities being almost indistinguishable.
    
   \item {\em Prograde vs. retrograde orbits:}  GCs initialized on retrograde orbit reative to the parent DG's orbit around the MW generally produce thicker (Fig.~\ref{fig:transverse_physical_width}) and hotter streams (Figs.~\ref{fig:tangential_vel}, \ref{fig:rad_sigma}, \ref{fig:L_Z_dispersion}) than those launched on prograde orbits. As shown in Figure \ref{fig:gc-dg-separation}), this is because GCs on retrograde orbits remain at smaller separations from the center-of-mass of their parent DG for a longer time and therefore experience greater heating than GCs on prograde orbits.
\end{enumerate}

\subsection{Comparisons with the GD-1 Stream}

While it is clear that many features such as the spur and gaps naturally arise from the tidal interactions between a GC and its parent DG on a GD-1-like orbit, the precise location of the spur in $\phi_1$  depend on the details of the  initial relative position and velocity between the parent DG and the progenitor GC.  While all streams shown were evolved for $\sim 3$~Gyr we also ran a limited number of runs for 6 Gyr. Most of these also produced streams with spurs but with fewer identifiable gaps and a less visible cocoon component compared to the ones presented. The absence of a distinct cocoon in longer runs may partly reflect phase mixing, as older debris becomes more spatially dispersed and its density contrast decreases. 

The observed thicknesses and velocity dispersions  and angular momentum dispersions of the thin stream and cocoon components of the GD-1 stream provide observational benchmarks  with which to assess the mechanism investigated in this paper.

\paragraph{Stream thickness} \citet{Valluri:2025} analyzed data from the Dark Energy Spectroscopic Instrument (DESI) Early Data Release and reported an angular width of $\sigma_{\phi_2}=0.149\pm0.014^\circ$ and $1.265\pm0.122^\circ$ for the thin stream and cocoon, respectively. Using a larger sample from DESI Data Release 2, \citet{Emma:2026} obtained somewhat larger widths of $0.23\pm0.01^\circ$ and $2.18\pm0.17^\circ$, respectively. In our study we do not separate out the thin stream and cocoon components so we compare our results to the broader cocoons. For our simulations streams on prograde orbits have $0.89^\circ \lesssim$ $\sigma_{\phi_2}$ $\lesssim$ $4.7^\circ$ while  those on retrograde orbits  have $1.2^\circ \lesssim$ $\sigma_{\phi_2}$ $\lesssim$ $10.8^\circ$, showing  that the observed values fall within the simulated ranges.

\paragraph{Velocity Dispersions}
Recently, \cite{Emma:2026} reported 
$\sigma_{v_{\phi_1}} = 41.36 \pm 4.98$ 
and $\sigma_{v_{\phi_2}} =3.62 \pm 0.65\,\mathrm{km\,s^{-1}}$ for the cocoon component. 
For our streams $\sigma_{v_{\phi_1}}$ is generally a factor of two or  three higher than $\sigma_{v_{\phi_2}}$. While most of our streams have  $\sigma_{v_{\phi_1}}<30$~\kms, a few streams on retrograde relative orbits have $\sigma_{v_{\phi_1}}\sim 40$~\kms\ but correspondingly higher $\sigma_{v_{\phi_2}}$ values. Our simulations also produce a similar pattern of a larger tangential velocity dispersion {\it along} the stream compared to perpendicular to the stream (although the ratio is smaller in our simulations). It is notable that {\em only cuspy} DG halos give rise to $\sigma_{v_{\phi_1}}>20$~\kms\ implying that if the observed high values in the GD-1 stream were produced by this mechanism the parent DG may have had a cuspy DM halo. 

The observed GD-1 stream shows line-of-sight velocity dispersions that are generally smaller than those of our simulated streams. The GD-1 stream's cocoon component  has a  dispersion of
$\sigma_{v_{\mathrm{gsr}}}=7.81\pm1.01\,\mathrm{km\,s^{-1}}$ \citep{Valluri:2025} to $\sigma_{v_{\mathrm{gsr}}}=6.13\pm0.75\,\mathrm{km\,s^{-1}}$ \citep{Emma:2026}. Most of our streams in cuspy halos are hotter with $6\lesssim\sigma_{v_{\mathrm{gsr}}} \lesssim 30$\kms\ but cored halos have lower dispersions ($2.6\lesssim\sigma_{v_{\mathrm{gsr}}}\lesssim 18$\kms).

\paragraph{Angular momentum dispersion} Using the identical dispersion-estimation procedure applied to our models, we once again use GD-1 data from \cite{Valluri:2025} to obtain $\sigma_{L_z} \approx 290\ \mathrm{kpc\ km \,s^{-1}}$.  As discussed with regard to Figure~\ref{fig:L_Z_dispersion} this value lies comfortably  within the range we obtain for retrograde streams in cuspy halos: $95\lesssim\sigma_{L_z}\lesssim 485 \, \mathrm{kpc\ km \,s^{-1}}$,  but is higher than the $\sigma_{L_z}$ values obtained for all cored halos as well as prograde cuspy halos.

\medskip

In this work, we have not attempted to fit the observations of the GD-1 stream. Nevertheless, the dependence of the stream-heating metrics on the initial position and velocity of the GC relative to its host DG, as well as on the mass and inner density profile (cuspy or cored) of the DG, suggests that the observed stream properties could be used to constrain the initial conditions under which GD-1 formed. Our simulations, particularly those involving GCs on retrograde orbits in cuspy halos, broadly reproduce the morphological and kinematic features observed in GD-1. These include spurs, gaps, and spatially extended, kinematically hot cocoons, with velocity dispersions along the stream exceeding those perpendicular to it. This qualitative agreement suggests that the physical mechanism explored here may provide a framework for future quantitative modeling of GD-1 and for constraining the conditions under which the stream formed.}

\subsection{Limitations and Future Improvements}

We made several simplifying assumptions in this work. 
\begin{itemize}
 \item {\em No preheating phase:} \citet{Malhan:2021}'s simulations  evolved the GC within its parent DG in isolation  for $\sim 3-4$~Gyr prior to being introduced into the MW potential. Due to limitations of the particle spray method employed here we did not simulate such a preheating phase. Furthermore, since we initialized the GC and its parent DG on an orbit at $\sim 17$~kpc from the Galactic center and evolve them on this orbit for only 3~Gyr the duration over which tidal heating occured was rather limited. 

 \item {\em Neglecting dynamical friction:} Since GD-1 is believed to be an accreted GC stream (it is on a retrograde orbit relative to the disk and is very metal poor) it  is very likely that it was dragged to its current location deep in the MW potential (galactocentric radius 14-22~kpc) by dynamical friction acting on its more massive parent DG over several Gyrs. We did not simulate this infall but made the assumption that as this process occurred the DG and its GC stayed bound to each other and that we are only observing the tidal disruption of this pair over the past 3 Gyrs. In future we will incorporate the full evolution from the virial radius. 

 \item {\em 
 Mass-loss in GC progenitor:} We do not model the mass loss and complete disruption of the progenitor; instead, the GC retains its full mass throughout the simulation. This choice is expected to modestly underestimate the velocity dispersions in the resulting debris, since continued mass loss adds a thin cold component to the stream.

 \item {\em Simulation of DG stream:} If GD-1 originated in an accreted DG and the observed morphological features are the result of relatively recent ($\sim 3$~Gyr) tidal interactions, the tidal debris of the parent DG should be located near the current orbit of GD-1 and would be discoverable in future surveys. In fact such debris, possibly from a fully disrupted DG has already been observed: the Kshir tidal stream \citep{Malhan2019KshirGD1} is on a very similar orbit to GD-1. Kshir is more metal rich ([Fe/H]$\sim -1.75$) and broader than GD-1 which is what one would expect from a more massive parent DG. In a future study we will jointly model DESI data on both the GD-1 and Kshir stream to test this hypothesis. 

 \item {\em Limited number of initial positions and velocities:} In this work we presented results for only four discrete initial positions of the GC along the $x$-axis relative to its parent DM halo and varied the initial velocities along the $y$-axis for 3 different eccentricity values. We carried out a few  test with the GC  offset in the $y$-direction with a velocity offset along $x$ on a prograde orbit. This setup (for the same evolution time) did not always produce a clear spur, suggesting that the relative initial position and velocity between the GC and its host halo plays a critical role in its generation.
\end{itemize}

Despite the above limitations we have demonstrated that spurs, gaps, broad and kinematically hot cocoons can be produced for a range of orbital initial conditions, and initial masses.  The fact that all the morphological and kinematic properties of the GD-1 stream can result from a single physical scenario indicate that  major modifications to the standard $\Lambda$CDM paradigm may not be required.

Additionally,  cocoon formation may also be occurring around other metal-poor GC streams. There are already observations of a hot cocoon and a spur in the extremely metal poor ([Fe/H]$=-3.36$) C-19 stream \citep{Mohammed:2026} and a cocoon in the Cocytos stream \citep{Aganze:2025}. Although Cocytos is fairly metal rich, the authors argue that it was likely accreted with Gaia-Sausage-Enceladus \citep{Belokurov:2018,Helmi:2018}. With Gaia DR4 and upcoming deep imaging surveys like LSST on Rubin and the High-Latitude-Wide-Area survey on Roman, combined with large spectroscopic surveys such as DESI and 4MOST, it is likely that many more ex-situ GC streams with spurs and cocoons will be discovered, motivating further improvements to the mechanism studied in this paper.

\section*{Data Availability}
Supplementary simulation movies accompanying this work are hosted in a preliminary Zenodo repository (DOI:  \href{https://zenodo.org/records/24126372?preview=1&token=eyJhbGciOiJIUzUxMiJ9.eyJpZCI6IjYxMmNiYzg2LWRhMTktNDNhZS05NDA3LWRjYmNhN2ZiYzc1ZSIsImRhdGEiOnt9LCJyYW5kb20iOiI5YzdhYTgwYzJkZjliYjhiOGMxY2U5MmY1NWNiYzhmNSJ9.A7x41ZoxHORAOamyIAsih173ykynnHsPePYZuo6Q32lQyz3ViWqgHghW0TIVKB59kQKqryKswskcFIcqcKT4tg }{10.5281/zenodo.24126372}).

\begin{acknowledgements}
We thank members of the Stellar Halos group at the University of Michigan and Eugene Vasiliev for helpful suggestions and discussion throughout the course of this work. BS thanks Arpit Arora for suggestions and discussions.
BS acknowledges support from the Rackham Merit Fellowship at the University of Michigan.  YC is supported by the Rackham Pre-Doctoral Fellowship at the University of Michigan. MV is supported by NASA ATP grant 80NSSC24K0938 and NSF grant 2510879.
\end{acknowledgements}

\software{AGAMA \citep{Vasiliev:2018},
NumPy \citep{harris2020array}, 
SciPy \citep{Scipy}, 
Astropy \citep{Astropy:2022}, 
emcee \citep{emcee}, 
gala \citep{Gala2017, Gala2022}, 
matplotlib \citep{Matplotlib}
 and the particle spray method from \cite{Chen:2025}.}


\appendix

\section{Assignment of the Perturber Scale Radius}
\label{app:scale_radius}

Our perturbers are modeled with spherical Dehnen density profiles \citep{Dehnen:1993}, which require a total mass and scale radius as input parameters. In the main text, the parent DG's halo mass $M_\mathrm{halo}$ is a free parameter  that spans a range of values. For each chosen mass, we assign a physically motivated scale radius by matching the Dehnen model to the structural properties expected for a NFW DM halo of the same virial mass.

Specifically, we assume that $M_\mathrm{halo}$ is equal to the virial mass $M_{200}$, defined as the mass enclosed within the radius $r_{200}$ where the mean density is 200 times the critical density of the Universe. We  compute the virial radius from,
\begin{equation}
r_{200} = \left(\frac{3 M_{200}}{4\pi (200\rho_{\rm c})}\right)^{1/3},
\end{equation}
where $\rho_{\rm c}$ is the critical density.
We estimate the halo concentration, $c_{200}$, using the subhalo mass--concentration relation of \citet{Moline:2017},

\begin{equation}
c_{200}=c_0 \left[1+\sum_{i=1}^3 \left[a_i \log\!\left(\frac{M_{200}}{10^8 h^{-1}M_\odot}\right)\right]^i\right]
\left[1+b\log (x_{\rm sub})\right],
\end{equation}

where $c_0=19.9$ sets the normalization, $a_i=\{-0.195,0.089,0.089\}$ are the polynomial coefficients describing the mass dependence, $b=-0.54$ gives the radial dependence of the concentration, and $x_{\rm sub}=r_{\rm sub}/r_{200,{\rm host}}$ is the subhalo distance from the host center in units of the host virial radius. We adopt $x_{\rm sub}=1$, corresponding to a subhalo located near the host virial radius, following \citet{Moline:2017}. 

The scale radius $r_s = r_{200}/c$ is adopted as the scale radius of the Dehnen potential used in the simulations, ensuring that each perturber has a size consistent with the internal structure expected for a cosmological halo of the same mass, ensuring that lower-mass halos are more concentrated and therefore more compact than higher-mass halos.

\section{Computation of velocity and angular momentum dispersion}
\label{app:spline_fit}

Starting from the particle sample selected in
Section~\ref{sec:transverse_width}, we divide the stream into $2^\circ$-wide bins. For each bin $j$ containing at least 20 stars in it, we calculate the median longitude $\widetilde{\phi}_{1,j}$ and median velocity $\widetilde{v}_j$. We estimate the uncertainty of each bin median using the asymptotic Gaussian standard error of the median, with the velocity dispersion estimated robustly from the median absolute deviation 
\begin{equation}
    \epsilon_j
    =
    \frac{1.2533}{\sqrt{n_j}}\,
    1.4826\,
    \mathrm{M}_{i\in j}
    \left|v_i-\widetilde{v}_j\right|,
    \label{eq:velocity_median_uncertainty}
\end{equation}
where $n_j$ is the number of particles in bin $j$, and $\widetilde{v}_j$ is the median velocity in that bin, and $\mathrm{M}_{i\in j}$ denotes the median over its particles. Thus, $\mathrm{M}_{i\in j}|v_i-\widetilde{v}_j|$ is the median absolute deviation.
To limit the influence of bins with very small estimated
uncertainties, we impose a floor
\begin{equation}
    \epsilon_{\mathrm{floor}}
    =
    \max\left[
        0.01\,\mathrm{km\,s^{-1}},
        \;0.25\,\mathrm{M}_{j:\,\epsilon_j>0}
        \left(\epsilon_j\right)
    \right],
    \label{eq:velocity_uncertainty_floor}
\end{equation}
and use
$\widehat{\epsilon}_j=\max(\epsilon_j,\epsilon_{\mathrm{floor}})$.
If no positive uncertainty estimates are available,
we adopt $\epsilon_{\mathrm{floor}}=0.01\,\mathrm{km\,s^{-1}}$.

We fit a cubic smoothing spline $f(\phi_1)$ to the binned median velocities, using weights $w_j=\widehat{\epsilon}j^{-1}$ and a smoothing parameter $s=N_{\rm bin}$, where $N_{\rm bin}$ is the number of bins satisfying the minimum particle-count requirement. The spline knots are selected automatically to satisfy the smoothing condition
\begin{equation}
    \sum_{j=1}^{N_{\rm bin}}
    \left[\frac{\widetilde{v}_j-f(\widetilde{\phi}_{1,j})}{\widehat{\epsilon}_j}\right]^2\leq s.
\end{equation}
At least four qualifying bins are required to construct the spline.

To reduce sensitivity to the behavior of the spline near its boundaries, we restrict the dispersion measurement to particles with longitudes in the interval
\begin{equation}
\min_j(\widetilde{\phi}_{1,j})+2^\circ
\leq \phi_{1,i} \leq
\max_j(\widetilde{\phi}_{1,j})-2^\circ.
\label{eq}
\end{equation}
The outermost qualifying bins remain included in the spline fit. 

For each retained particle, we calculate the velocity residual
\begin{equation}
\delta v_i=v_i-f(\phi_{1,i}).
\end{equation}
We then define the residual velocity dispersion as
\begin{equation}
\sigma_v =
\left[
\frac{1}{N_{\rm p}}
\sum_{i=1}^{N_{\rm p}}
\left(\delta v_i-\overline{\delta v}\right)^2
\right]^{1/2},
\qquad
\overline{\delta v} =
\frac{1}{N_{\rm p}}
\sum_{i=1}^{N_{\rm p}}\delta v_i,
\label{eq}
\end{equation}
where $N_{\rm p}$ is the number of retained particles. Each particle contributes equally to this estimator. We apply this procedure independently to $v_{\phi_1}$, $v_{\phi_2}$, and $v_{\rm gsr}$ obtaining one dispersion for each component over the retained extent of each stream.  

We use an analogous method to fit a spline to the $L_z({\phi_1})$ track, detrend it and compute the dispersion in angular momentum $L_z$.

\bibliographystyle{aasjournalv7.1}
\bibliography{main}

@ARTICLE{Gajda:2016,
       author = {{Gajda}, Grzegorz and {{\L}okas}, Ewa L.},
        title = "{On the Tidal Radius of Satellites on Prograde and Retrograde Orbits}",
      journal = {\apj},
         year = 2016,
        month = mar,
       volume = {819},
       number = {1},
          eid = {20},
        pages = {20},
          doi = {10.3847/0004-637X/819/1/20},
archivePrefix = {arXiv},
       eprint = {1508.03149},
 primaryClass = {astro-ph.GA},
       adsurl = {https://scixplorer.org/abs/2016ApJ...819...20G}
}

@ARTICLE{Tiongco:2016,
       author = {{Tiongco}, Maria A. and {Vesperini}, Enrico and {Varri}, Anna Lisa},
        title = "{Kinematical evolution of tidally limited star clusters: the role of retrograde stellar orbits}",
      journal = {\mnras},
         year = 2016,
        month = sep,
       volume = {461},
       number = {1},
        pages = {402-411},
          doi = {10.1093/mnras/stw1341},
archivePrefix = {arXiv},
       eprint = {1606.06743},
 primaryClass = {astro-ph.GA},
       adsurl = {https://scixplorer.org/abs/2016MNRAS.461..402T}
}

@ARTICLE{Toomre:1972,
       author = {{Toomre}, Alar and {Toomre}, Juri},
        title = "{Galactic Bridges and Tails}",
      journal = {\apj},
         year = 1972,
        month = dec,
       volume = {178},
        pages = {623-666},
          doi = {10.1086/151823},
       adsurl = {https://scixplorer.org/abs/1972ApJ...178..623T}
}

@ARTICLE{Keenan:1975,
       author = {{Keenan}, D.~W. and {Innanen}, K.~A.},
        title = "{Numerical investigation of galactic tidal effects on spherical stellar systems.}",
      journal = {\aj},
         year = 1975,
        month = apr,
       volume = {80},
        pages = {290-302},
          doi = {10.1086/111744},
       adsurl = {https://scixplorer.org/abs/1975AJ.....80..290K}
}

@ARTICLE{Mohammed:2026,
       author = {{Mohammed}, Nasser and {Tang}, Joseph Y. and {Li}, Ting S. and {Koposov}, Sergey E. and {Carlberg}, Raymond G. and {Jarvis}, Emma and {Li}, Andrew P. and {Sandford}, Nathan and {Medina}, Gustavo E. and {Wang}, Wenting and {Valluri}, Monica and {Riley}, Alexander H. and {Beraldo e Silva}, Leandro and {Najita}, Joan and {Lambert}, Mika and {Li}, Songting and {Aguilar}, J. and {Ahlen}, S. and {Bianchi}, D. and {Brooks}, D. and {Claybaugh}, T. and {Cooper}, A.~P. and {de la Macorra}, A. and {Forero-Romero}, J.~E. and {Gazta{\~n}aga}, E. and {Gontcho}, S. Gontcho A and {Gutierrez}, G. and {Joyce}, R. and {Juneau}, S. and {Kehoe}, R. and {Kisner}, T. and {Kremin}, A. and {Landriau}, M. and {Le Guillou}, L. and {Manera}, M. and {Meisner}, A. and {Miquel}, R. and {Nadathur}, S. and {Percival}, W.~J. and {Prada}, F. and {P{\'e}rez-R{\`a}fols}, I. and {Rossi}, G. and {Sanchez}, E. and {Schlegel}, D. and {Silber}, J. and {Sprayberry}, D. and {Tarl{\'e}}, G. and {Weaver}, B.~A. and {Zhou}, R. and {Zou}, H.},
        title = "{The Kinematically Hot, Extremely Metal-Poor C-19 Stellar Stream in DESI DR2}",
      journal = {arXiv e-prints},
         year = 2026,
        month = mar,
          eid = {arXiv:2603.11171},
        pages = {arXiv:2603.11171},
          doi = {10.48550/arXiv.2603.11171},
archivePrefix = {arXiv},
       eprint = {2603.11171},
 primaryClass = {astro-ph.GA},
       adsurl = {https://ui.adsabs.harvard.edu/abs/2026arXiv260311171M}
}

@ARTICLE{Aganze:2025,
       author = {{Aganze}, Christian and {Chandra}, Vedant and {Wechsler}, Risa H. and {Li}, Ting S. and {Koposov}, Sergey E. and {Beraldo Silva}, Leandro and {Carrillo}, Andreia and {Riley}, Alexander H. and {Valluri}, Monica and {Gnedin}, Oleg Y. and {Heiger}, Mairead and {Rockosi}, Constance and {Carlberg}, Raymond and {Bystr{\"o}m}, Amanda and {Kizhuprakkat}, Namitha and {Lambert}, Mika and {Kim}, Bokyoung and {Medina}, Gustavo and {Allende Prieto}, Carlos and {Aguilar}, Jessica Nicole and {Ahlen}, Steven and {Bianchi}, Davide and {Brooks}, David and {Claybaugh}, Todd T. and {Cooper}, Andrew P. and {de la Macorra}, Axel and {Dey}, Arjun and {Doel}, Peter and {Forero-Romero}, Jaime E. and {Gazta{\~n}aga}, Enrique and {Gontcho}, Satya A. and {Gutierrez}, Gaston and {Ishak}, Mustapha and {Kisner}, Theodore and {Kremin}, Anthony and {Lahav}, Ofer and {Landriau}, Martin and {Le Guillou}, Laurent and {Meisner}, Aaron and {Miquel}, Ramon and {Palanque-Delabrouille}, Nathalie and {Prada}, Francisco and {P{\'e}rez-R{\`a}fols}, Ignasi and {Rossi}, Graziano and {Sanchez}, Eusebio and {Schubnell}, Michael and {Sprayberry}, David and {Tarl{\'e}}, Gregory and {Weaver}, Benjamin A. and {Zou}, Hu},
        title = "{The Cocytos Stream: A Disrupted Globular Cluster from our Last Major Merger?}",
      journal = {arXiv e-prints},
         year = 2025,
        month = apr,
          eid = {arXiv:2504.11687},
        pages = {arXiv:2504.11687},
          doi = {10.48550/arXiv.2504.11687},
archivePrefix = {arXiv},
       eprint = {2504.11687},
 primaryClass = {astro-ph.GA},
       adsurl = {https://ui.adsabs.harvard.edu/abs/2025arXiv250411687A}
}

@Article{harris2020array,
 title         = {Array programming with {NumPy}},
 author        = {Charles R. Harris and K. Jarrod Millman and St{\'{e}}fan J.
                 van der Walt and Ralf Gommers and Pauli Virtanen and David
                 Cournapeau and Eric Wieser and Julian Taylor and Sebastian
                 Berg and Nathaniel J. Smith and Robert Kern and Matti Picus
                 and Stephan Hoyer and Marten H. van Kerkwijk and Matthew
                 Brett and Allan Haldane and Jaime Fern{\'{a}}ndez del
                 R{\'{i}}o and Mark Wiebe and Pearu Peterson and Pierre
                 G{\'{e}}rard-Marchant and Kevin Sheppard and Tyler Reddy and
                 Warren Weckesser and Hameer Abbasi and Christoph Gohlke and
                 Travis E. Oliphant},
 year          = {2020},
 month         = sep,
 journal       = {Nature},
 volume        = {585},
 number        = {7825},
 pages         = {357--362},
 doi           = {10.1038/s41586-020-2649-2},
 publisher     = {Springer Science and Business Media {LLC}},
 url           = {https://doi.org/10.1038/s41586-020-2649-2}
}

@ARTICLE{Helmi:2018,
       author = {{Helmi}, Amina and {Babusiaux}, Carine and {Koppelman}, Helmer H. and {Massari}, Davide and {Veljanoski}, Jovan and {Brown}, Anthony G.~A.},
        title = "{The merger that led to the formation of the Milky Way's inner stellar halo and thick disk}",
      journal = {\nat},
         year = 2018,
        month = oct,
       volume = {563},
       number = {7729},
        pages = {85-88},
          doi = {10.1038/s41586-018-0625-x},
archivePrefix = {arXiv},
       eprint = {1806.06038},
 primaryClass = {astro-ph.GA},
       adsurl = {https://ui.adsabs.harvard.edu/abs/2018Natur.563...85H}
}

@ARTICLE{Belokurov:2018,
       author = {{Belokurov}, V. and {Erkal}, D. and {Evans}, N.~W. and {Koposov}, S.~E. and {Deason}, A.~J.},
        title = "{Co-formation of the disc and the stellar halo}",
      journal = {\mnras},
         year = 2018,
        month = jul,
       volume = {478},
       number = {1},
        pages = {611-619},
          doi = {10.1093/mnras/sty982},
archivePrefix = {arXiv},
       eprint = {1802.03414},
 primaryClass = {astro-ph.GA},
       adsurl = {https://ui.adsabs.harvard.edu/abs/2018MNRAS.478..611B}
}

@ARTICLE{Astropy:2022,
       author = {{Astropy Collaboration} and {Price-Whelan}, Adrian M. and {Lim}, Pey Lian and {Earl}, Nicholas and {Starkman}, Nathaniel and {Bradley}, Larry and {Shupe}, David L. and {Patil}, Aarya A. and {Corrales}, Lia and {Brasseur}, C.~E. and {N{\"o}the}, Maximilian and {Donath}, Axel and {Tollerud}, Erik and {Morris}, Brett M. and {Ginsburg}, Adam and {Vaher}, Eero and {Weaver}, Benjamin A. and {Tocknell}, James and {Jamieson}, William and {van Kerkwijk}, Marten H. and {Robitaille}, Thomas P. and {Merry}, Bruce and {Bachetti}, Matteo and {G{\"u}nther}, H. Moritz and {Aldcroft}, Thomas L. and {Alvarado-Montes}, Jaime A. and {Archibald}, Anne M. and {B{\'o}di}, Attila and {Bapat}, Shreyas and {Barentsen}, Geert and {Baz{\'a}n}, Juanjo and {Biswas}, Manish and {Boquien}, M{\'e}d{\'e}ric and {Burke}, D.~J. and {Cara}, Daria and {Cara}, Mihai and {Conroy}, Kyle E. and {Conseil}, Simon and {Craig}, Matthew W. and {Cross}, Robert M. and {Cruz}, Kelle L. and {D'Eugenio}, Francesco and {Dencheva}, Nadia and {Devillepoix}, Hadrien A.~R. and {Dietrich}, J{\"o}rg P. and {Eigenbrot}, Arthur Davis and {Erben}, Thomas and {Ferreira}, Leonardo and {Foreman-Mackey}, Daniel and {Fox}, Ryan and {Freij}, Nabil and {Garg}, Suyog and {Geda}, Robel and {Glattly}, Lauren and {Gondhalekar}, Yash and {Gordon}, Karl D. and {Grant}, David and {Greenfield}, Perry and {Groener}, Austen M. and {Guest}, Steve and {Gurovich}, Sebastian and {Handberg}, Rasmus and {Hart}, Akeem and {Hatfield-Dodds}, Zac and {Homeier}, Derek and {Hosseinzadeh}, Griffin and {Jenness}, Tim and {Jones}, Craig K. and {Joseph}, Prajwel and {Kalmbach}, J. Bryce and {Karamehmetoglu}, Emir and {Ka{\l}uszy{\'n}ski}, Miko{\l}aj and {Kelley}, Michael S.~P. and {Kern}, Nicholas and {Kerzendorf}, Wolfgang E. and {Koch}, Eric W. and {Kulumani}, Shankar and {Lee}, Antony and {Ly}, Chun and {Ma}, Zhiyuan and {MacBride}, Conor and {Maljaars}, Jakob M. and {Muna}, Demitri and {Murphy}, N.~A. and {Norman}, Henrik and {O'Steen}, Richard and {Oman}, Kyle A. and {Pacifici}, Camilla and {Pascual}, Sergio and {Pascual-Granado}, J. and {Patil}, Rohit R. and {Perren}, Gabriel I. and {Pickering}, Timothy E. and {Rastogi}, Tanuj and {Roulston}, Benjamin R. and {Ryan}, Daniel F. and {Rykoff}, Eli S. and {Sabater}, Jose and {Sakurikar}, Parikshit and {Salgado}, Jes{\'u}s and {Sanghi}, Aniket and {Saunders}, Nicholas and {Savchenko}, Volodymyr and {Schwardt}, Ludwig and {Seifert-Eckert}, Michael and {Shih}, Albert Y. and {Jain}, Anany Shrey and {Shukla}, Gyanendra and {Sick}, Jonathan and {Simpson}, Chris and {Singanamalla}, Sudheesh and {Singer}, Leo P. and {Singhal}, Jaladh and {Sinha}, Manodeep and {Sip{\H{o}}cz}, Brigitta M. and {Spitler}, Lee R. and {Stansby}, David and {Streicher}, Ole and {{\v{S}}umak}, Jani and {Swinbank}, John D. and {Taranu}, Dan S. and {Tewary}, Nikita and {Tremblay}, Grant R. and {de Val-Borro}, Miguel and {Van Kooten}, Samuel J. and {Vasovi{\'c}}, Zlatan and {Verma}, Shresth and {de Miranda Cardoso}, Jos{\'e} Vin{\'\i}cius and {Williams}, Peter K.~G. and {Wilson}, Tom J. and {Winkel}, Benjamin and {Wood-Vasey}, W.~M. and {Xue}, Rui and {Yoachim}, Peter and {Zhang}, Chen and {Zonca}, Andrea and {Astropy Project Contributors}},
        title = "{The Astropy Project: Sustaining and Growing a Community-oriented Open-source Project and the Latest Major Release (v5.0) of the Core Package}",
      journal = {\apj},
         year = 2022,
        month = aug,
       volume = {935},
       number = {2},
          eid = {167},
        pages = {167},
          doi = {10.3847/1538-4357/ac7c74},
archivePrefix = {arXiv},
       eprint = {2206.14220},
 primaryClass = {astro-ph.IM},
       adsurl = {https://ui.adsabs.harvard.edu/abs/2022ApJ...935..167A}
}

@ARTICLE{Miyamoto_Nagai_1975,
       author = {{Miyamoto}, M. and {Nagai}, R.},
        title = "{Three-Dimensional Models for the Distribution of Mass in Galaxies}",
      journal = {\pasj},
         year = 1975,
        month = dec,
       volume = {27},
       number = {4},
        pages = {533-543},
          doi = {10.1093/pasj/27.4.533},
       adsurl = {https://ui.adsabs.harvard.edu/abs/1975PASJ...27..533M}
}

@article{Malhan:2019,
  author = {Khyati Malhan and Rodrigo A. Ibata},
  title = {Constraining the Milky Way halo potential with the GD-1 stellar stream},
  journal = {Monthly Notices of the Royal Astronomical Society},
  volume = {486},
  number = {3},
  pages = {2995--3005},
  year = {2019},
  doi = {10.1093/mnras/stz1035},
  url = {https://doi.org/10.1093/mnras/stz1035}
}

@ARTICLE{Malhan:2022,
       author = {{Malhan}, Khyati and {Valluri}, Monica and {Freese}, Katherine and {Ibata}, Rodrigo A.},
        title = "{New Constraints on the Dark Matter Density Profiles of Dwarf Galaxies from Proper Motions of Globular Cluster Streams}",
      journal = {\apjl},
         year = 2022,
        month = dec,
       volume = {941},
       number = {2},
          eid = {L38},
        pages = {L38},
          doi = {10.3847/2041-8213/aca6e5},
archivePrefix = {arXiv},
       eprint = {2201.03571},
 primaryClass = {astro-ph.GA},
       adsurl = {https://ui.adsabs.harvard.edu/abs/2022ApJ...941L..38M}
}

@article{Pontzen:2012,
adsurl = {http://adsabs.harvard.edu/abs/2012MNRAS.421.3464P},
archiveprefix = {arXiv},
author = {{Pontzen}, A. and {Governato}, F.},
doi = {10.1111/j.1365-2966.2012.20571.x},
eprint = {1106.0499},
journal = {\mnras},
month = apr,
pages = {3464-3471},
primaryclass = {astro-ph.CO},
title = {{How supernova feedback turns dark matter cusps into cores}},
volume = 421,
year = 2012}

@article{Lazar:2020,
adsurl = {https://ui.adsabs.harvard.edu/abs/2020MNRAS.497.2393L},
archiveprefix = {arXiv},
author = {{Lazar}, Alexandres and {Bullock}, James S. and {Boylan-Kolchin}, Michael and {Chan}, T.~K. and {Hopkins}, Philip F. and {Graus}, Andrew S. and {Wetzel}, Andrew and {El-Badry}, Kareem and {Wheeler}, Coral and {Straight}, Maria C. and {Kere{\v{s}}}, Du{\v{s}}an and {Faucher-Gigu{`e}re}, Claude-Andr{'e} and {Fitts}, Alex and {Garrison-Kimmel}, Shea},
doi = {10.1093/mnras/staa2101},
eprint = {2004.10817},
journal = {\mnras},
month = sep,
number = {2},
pages = {2393-2417},
primaryclass = {astro-ph.GA},
title = {{A dark matter profile to model diverse feedback-induced core sizes of {\ensuremath{\Lambda}}CDM haloes}},
volume = {497},
year = 2020}

@ARTICLE{Tulin_Yu:2018,
       author = {{Tulin}, Sean and {Yu}, Hai-Bo},
        title = "{Dark matter self-interactions and small scale structure}",
      journal = {\physrep},
         year = 2018,
        month = feb,
       volume = {730},
        pages = {1-57},
          doi = {10.1016/j.physrep.2017.11.004},
archivePrefix = {arXiv},
       eprint = {1705.02358},
 primaryClass = {hep-ph},
       adsurl = {https://ui.adsabs.harvard.edu/abs/2018PhR...730....1T}
}

@ARTICLE{Hu:2000,
       author = {{Hu}, Wayne and {Barkana}, Rennan and {Gruzinov}, Andrei},
        title = "{Fuzzy Cold Dark Matter: The Wave Properties of Ultralight Particles}",
      journal = {\prl},
         year = 2000,
        month = aug,
       volume = {85},
       number = {6},
        pages = {1158-1161},
          doi = {10.1103/PhysRevLett.85.1158},
archivePrefix = {arXiv},
       eprint = {astro-ph/0003365},
 primaryClass = {astro-ph},
       adsurl = {https://ui.adsabs.harvard.edu/abs/2000PhRvL..85.1158H}
}

@ARTICLE{Hui:2021,
       author = {{Hui}, Lam},
        title = "{Wave Dark Matter}",
      journal = {\araa},
         year = 2021,
        month = sep,
       volume = {59},
        pages = {247-289},
          doi = {10.1146/annurev-astro-120920-010024},
archivePrefix = {arXiv},
       eprint = {2101.11735},
 primaryClass = {astro-ph.CO},
       adsurl = {https://ui.adsabs.harvard.edu/abs/2021ARA&A..59..247H}
}

@misc{Palau:2024,
      title={Constraining the potential of the Milky Way using stellar streams and the Inverse Time Integration method}, 
      author={C. G. Palau and W. Wang and J. Han},
      year={2024},
      eprint={2412.15091},
      archivePrefix={arXiv},
      primaryClass={astro-ph.GA},
      url={https://arxiv.org/abs/2412.15091}, 
}

@ARTICLE{Koposov:2010,
       author = {{Koposov}, Sergey E. and {Rix}, Hans-Walter and {Hogg}, David W.},
        title = "{Constraining the Milky Way Potential with a Six-Dimensional Phase-Space Map of the GD-1 Stellar Stream}",
      journal = {\apj},
         year = 2010,
        month = mar,
       volume = {712},
       number = {1},
        pages = {260-273},
          doi = {10.1088/0004-637X/712/1/260},
archivePrefix = {arXiv},
       eprint = {0907.1085},
 primaryClass = {astro-ph.GA},
       adsurl = {https://ui.adsabs.harvard.edu/abs/2010ApJ...712..260K}
}

@ARTICLE{Chen:2025,
       author = {{Chen}, Yingtian and {Valluri}, Monica and {Gnedin}, Oleg Y. and {Ash}, Neil},
        title = "{Improved Particle Spray Algorithm for Modeling Globular Cluster Streams}",
      journal = {\apjs},
         year = 2025,
        month = feb,
       volume = {276},
       number = {2},
          eid = {32},
        pages = {32},
          doi = {10.3847/1538-4365/ad9904},
archivePrefix = {arXiv},
       eprint = {2408.01496},
 primaryClass = {astro-ph.GA},
       adsurl = {https://ui.adsabs.harvard.edu/abs/2025ApJS..276...32C}
}

@BOOK{BT:2008,
       author = {{Binney}, James and {Tremaine}, Scott},
        title = "{Galactic Dynamics: Second Edition}",
         year = 2008,
       adsurl = {https://ui.adsabs.harvard.edu/abs/2008gady.book.....B}
}

@article{Bonaca:2019,
   title={The Spur and the Gap in GD-1: Dynamical Evidence for a Dark Substructure in the Milky Way Halo},
   volume={880},
   ISSN={1538-4357},
   url={http://dx.doi.org/10.3847/1538-4357/ab2873},
   DOI={10.3847/1538-4357/ab2873},
   number={1},
   journal={The Astrophysical Journal},
   publisher={American Astronomical Society},
   author={Bonaca, Ana and Hogg, David W. and Price-Whelan, Adrian M. and Conroy, Charlie},
   year={2019},
   month=jul, pages={38} }

@article{Malhan:2021,
       author = {{Malhan}, Khyati and {Valluri}, Monica and {Freese}, Katherine},
        title = "{Probing the nature of dark matter with accreted globular cluster streams}",
      journal = {\mnras},
         year = 2021,
        month = feb,
       volume = {501},
       number = {1},
        pages = {179-200},
          doi = {10.1093/mnras/staa3597},
archivePrefix = {arXiv},
       eprint = {2005.12919},
 primaryClass = {astro-ph.GA},
       adsurl = {https://ui.adsabs.harvard.edu/abs/2021MNRAS.501..179M}
}

@article{Vasiliev:2018,
    author = {Vasiliev, Eugene},
    title = {AGAMA: action-based galaxy modelling architecture},
    journal = {Monthly Notices of the Royal Astronomical Society},
    volume = {482},
    number = {2},
    pages = {1525-1544},
    year = {2019},
    month = {10},
    issn = {0035-8711},
    doi = {10.1093/mnras/sty2672},
    url = {https://doi.org/10.1093/mnras/sty2672},
    eprint = {https://academic.oup.com/mnras/article-pdf/482/2/1525/26288818/sty2672.pdf},
}

@ARTICLE{emcee,
       author = {{Foreman-Mackey}, Daniel and {Hogg}, David W. and {Lang}, Dustin and {Goodman}, Jonathan},
        title = "{emcee: The MCMC Hammer}",
      journal = {\pasp},
         year = 2013,
        month = mar,
       volume = {125},
       number = {925},
        pages = {306},
          doi = {10.1086/670067},
archivePrefix = {arXiv},
       eprint = {1202.3665},
 primaryClass = {astro-ph.IM},
       adsurl = {https://ui.adsabs.harvard.edu/abs/2013PASP..125..306F}
}

@ARTICLE{Matplotlib,
       author = {{Hunter}, John D.},
        title = "{Matplotlib: A 2D Graphics Environment}",
      journal = {Computing in Science and Engineering},
         year = 2007,
        month = jan,
       volume = {9},
       number = {3},
        pages = {90-95},
          doi = {10.1109/MCSE.2007.55},
       adsurl = {https://ui.adsabs.harvard.edu/abs/2007CSE.....9...90H}
}

@software{Gala2022,
       author = {{Price-Whelan}, Adrian and {Sip{\H{o}}cz}, Brigitta and {Wagg}, Tom and {Starkman}, Nathaniel and {Lilleengen}, Sophia and {NGC} and {Lenz}, Daniel and {Greco}, Johnny and {Akeemlh} and {Foreman-Mackey}, Dan and {HNLala} and {Lim}, P.~L. and {Oh}, Semyeong and {Koposov}, Sergey and {Major}, Syrtis},
        title = "{adrn/gala: v1.6.1}",
         year = 2022,
        month = nov,
          eid = {10.5281/zenodo.7299506},
          doi = {10.5281/zenodo.7299506},
      version = {v1.6.1},
    publisher = {Zenodo},
       adsurl = {https://ui.adsabs.harvard.edu/abs/2022zndo...7299506P}
}

@ARTICLE{Gala2017,
       author = {{Price-Whelan}, Adrian M.},
        title = "{Gala: A Python package for galactic dynamics}",
      journal = {The Journal of Open Source Software},
         year = 2017,
        month = oct,
       volume = {2},
          eid = {388},
        pages = {388},
          doi = {10.21105/joss.00388},
       adsurl = {https://ui.adsabs.harvard.edu/abs/2017JOSS....2..388P}
}

@ARTICLE{Scipy,
       author = {{Virtanen}, Pauli and {Gommers}, Ralf and {Oliphant}, Travis E. and {Haberland}, Matt and {Reddy}, Tyler and {Cournapeau}, David and {Burovski}, Evgeni and {Peterson}, Pearu and {Weckesser}, Warren and {Bright}, Jonathan and {van der Walt}, St{\'e}fan J. and {Brett}, Matthew and {Wilson}, Joshua and {Millman}, K. Jarrod and {Mayorov}, Nikolay and {Nelson}, Andrew R.~J. and {Jones}, Eric and {Kern}, Robert and {Larson}, Eric and {Carey}, C.~J. and {Polat}, {\.I}lhan and {Feng}, Yu and {Moore}, Eric W. and {VanderPlas}, Jake and {Laxalde}, Denis and {Perktold}, Josef and {Cimrman}, Robert and {Henriksen}, Ian and {Quintero}, E.~A. and {Harris}, Charles R. and {Archibald}, Anne M. and {Ribeiro}, Ant{\^o}nio H. and {Pedregosa}, Fabian and {van Mulbregt}, Paul and {SciPy 1.  0 Contributors}},
        title = "{SciPy 1.0: fundamental algorithms for scientific computing in Python}",
      journal = {Nature Medicine},
         year = 2020,
        month = feb,
       volume = {17},
        pages = {261-272},
          doi = {10.1038/s41592-019-0686-2},
archivePrefix = {arXiv},
       eprint = {1907.10121},
 primaryClass = {cs.MS},
       adsurl = {https://ui.adsabs.harvard.edu/abs/2020NatMe..17..261V}
}

@ARTICLE{Malhan:2019_Cocoon,
       author = {{Malhan}, Khyati and {Ibata}, Rodrigo A. and {Carlberg}, Raymond G. and {Valluri}, Monica and {Freese}, Katherine},
        title = "{Butterfly in a Cocoon, Understanding the Origin and Morphology of Globular Cluster Streams: The Case of GD-1}",
      journal = {\apj},
         year = 2019,
        month = aug,
       volume = {881},
       number = {2},
          eid = {106},
        pages = {106},
          doi = {10.3847/1538-4357/ab2e07},
archivePrefix = {arXiv},
       eprint = {1903.08141},
 primaryClass = {astro-ph.GA},
       adsurl = {https://ui.adsabs.harvard.edu/abs/2019ApJ...881..106M}
}

@ARTICLE{Ibata:2024,
       author = {{Ibata}, Rodrigo and {Malhan}, Khyati and {Tenachi}, Wassim and {Ardern-Arentsen}, Anke and {Bellazzini}, Michele and {Bianchini}, Paolo and {Bonifacio}, Piercarlo and {Caffau}, Elisabetta and {Diakogiannis}, Foivos and {Errani}, Raphael and {Famaey}, Benoit and {Ferrone}, Salvatore and {Martin}, Nicolas F. and {di Matteo}, Paola and {Monari}, Giacomo and {Renaud}, Florent and {Starkenburg}, Else and {Thomas}, Guillaume and {Viswanathan}, Akshara and {Yuan}, Zhen},
        title = "{Charting the Galactic Acceleration Field. II. A Global Mass Model of the Milky Way from the STREAMFINDER Atlas of Stellar Streams Detected in Gaia DR3}",
      journal = {\apj},
         year = 2024,
        month = jun,
       volume = {967},
       number = {2},
          eid = {89},
        pages = {89},
          doi = {10.3847/1538-4357/ad382d},
archivePrefix = {arXiv},
       eprint = {2311.17202},
 primaryClass = {astro-ph.GA},
       adsurl = {https://ui.adsabs.harvard.edu/abs/2024ApJ...967...89I}
}

@ARTICLE{Bonaca_2020,
       author = {{Bonaca}, Ana and {Conroy}, Charlie and {Hogg}, David W. and {Cargile}, Phillip A. and {Caldwell}, Nelson and {Naidu}, Rohan P. and {Price-Whelan}, Adrian M. and {Speagle}, Joshua S. and {Johnson}, Benjamin D.},
        title = "{High-resolution Spectroscopy of the GD-1 Stellar Stream Localizes the Perturber near the Orbital Plane of Sagittarius}",
      journal = {\apjl},
         year = 2020,
        month = apr,
       volume = {892},
       number = {2},
          eid = {L37},
        pages = {L37},
          doi = {10.3847/2041-8213/ab800c},
archivePrefix = {arXiv},
       eprint = {2001.07215},
 primaryClass = {astro-ph.GA},
       adsurl = {https://ui.adsabs.harvard.edu/abs/2020ApJ...892L..37B}
}

@ARTICLE{Dillamore:2022,
       author = {{Dillamore}, Adam M. and {Belokurov}, Vasily and {Evans}, N. Wyn and {Price-Whelan}, Adrian M.},
        title = "{The impact of a massive Sagittarius dSph on GD-1-like streams}",
      journal = {\mnras},
         year = 2022,
        month = oct,
       volume = {516},
       number = {2},
        pages = {1685-1703},
          doi = {10.1093/mnras/stac2311},
archivePrefix = {arXiv},
       eprint = {2205.13547},
 primaryClass = {astro-ph.GA},
       adsurl = {https://ui.adsabs.harvard.edu/abs/2022MNRAS.516.1685D}
}

@ARTICLE{Dehnen:2002,
       author = {{Dehnen}, Walter},
        title = "{A Hierarchical <E10>O</E10>(N) Force Calculation Algorithm}",
      journal = {Journal of Computational Physics},
         year = 2002,
        month = jun,
       volume = {179},
       number = {1},
        pages = {27-42},
          doi = {10.1006/jcph.2002.7026},
archivePrefix = {arXiv},
       eprint = {astro-ph/0202512},
 primaryClass = {astro-ph},
       adsurl = {https://ui.adsabs.harvard.edu/abs/2002JCoPh.179...27D}
}

@ARTICLE{Bullock:2017,
       author = {{Bullock}, James S. and {Boylan-Kolchin}, Michael},
        title = "{Small-Scale Challenges to the {\ensuremath{\Lambda}}CDM Paradigm}",
      journal = {\araa},
         year = 2017,
        month = aug,
       volume = {55},
       number = {1},
        pages = {343-387},
          doi = {10.1146/annurev-astro-091916-055313},
archivePrefix = {arXiv},
       eprint = {1707.04256},
 primaryClass = {astro-ph.CO},
       adsurl = {https://ui.adsabs.harvard.edu/abs/2017ARA&A..55..343B}
}

@ARTICLE{Grillmair:2006,
       author = {{Grillmair}, C.~J. and {Dionatos}, O.},
        title = "{Detection of a 63{\textdegree} Cold Stellar Stream in the Sloan Digital Sky Survey}",
      journal = {\apjl},
         year = 2006,
        month = may,
       volume = {643},
       number = {1},
        pages = {L17-L20},
          doi = {10.1086/505111},
archivePrefix = {arXiv},
       eprint = {astro-ph/0604332},
 primaryClass = {astro-ph},
       adsurl = {https://ui.adsabs.harvard.edu/abs/2006ApJ...643L..17G}
}

@ARTICLE{deBoer:2020,
       author = {{de Boer}, T.~J.~L. and {Erkal}, D. and {Gieles}, M.},
        title = "{A closer look at the spur, blob, wiggle, and gaps in GD-1}",
      journal = {\mnras},
         year = 2020,
        month = jun,
       volume = {494},
       number = {4},
        pages = {5315-5332},
          doi = {10.1093/mnras/staa917},
archivePrefix = {arXiv},
       eprint = {1911.05745},
 primaryClass = {astro-ph.GA},
       adsurl = {https://ui.adsabs.harvard.edu/abs/2020MNRAS.494.5315D}
}

@ARTICLE{Adams:2025,
       author = {{Adams}, Duncan K. and {Parikh}, Aditya and {Slone}, Oren and {Essig}, Rouven and {Kaplinghat}, Manoj and {Price-Whelan}, Adrian M.},
        title = "{Semianalytic Modeling of Dark Matter Subhalo Encounters with Thin Stellar Streams: Statistical Predictions for GD-1-like Streams in Cold Dark Matter}",
      journal = {\apj},
         year = 2025,
        month = sep,
       volume = {991},
       number = {1},
          eid = {66},
        pages = {66},
          doi = {10.3847/1538-4357/adf740},
archivePrefix = {arXiv},
       eprint = {2412.13144},
 primaryClass = {astro-ph.GA},
       adsurl = {https://ui.adsabs.harvard.edu/abs/2025ApJ...991...66A}
}

@ARTICLE{Doke:2022,
       author = {{Doke}, Yuka and {Hattori}, Kohei},
        title = "{Probability of Forming Gaps in the GD-1 Stream by Close Encounters of Globular Clusters}",
      journal = {\apj},
         year = 2022,
        month = dec,
       volume = {941},
       number = {2},
          eid = {129},
        pages = {129},
          doi = {10.3847/1538-4357/aca090},
archivePrefix = {arXiv},
       eprint = {2203.15481},
 primaryClass = {astro-ph.GA},
       adsurl = {https://ui.adsabs.harvard.edu/abs/2022ApJ...941..129D}
}

@ARTICLE{Carlberg:2025,
       author = {{Carlberg}, Raymond G.},
        title = "{GD-1 and the Milky Way Starless Subhalos}",
      journal = {arXiv e-prints},
         year = 2025,
        month = mar,
          eid = {arXiv:2503.13290},
        pages = {arXiv:2503.13290},
          doi = {10.48550/arXiv.2503.13290},
archivePrefix = {arXiv},
       eprint = {2503.13290},
 primaryClass = {astro-ph.GA},
       adsurl = {https://ui.adsabs.harvard.edu/abs/2025arXiv250313290C}
}

@ARTICLE{Dehnen:1993,
       author = {{Dehnen}, W.},
        title = "{A Family of Potential-Density Pairs for Spherical Galaxies and Bulges}",
      journal = {\mnras},
         year = 1993,
        month = nov,
       volume = {265},
        pages = {250},
          doi = {10.1093/mnras/265.1.250},
       adsurl = {https://ui.adsabs.harvard.edu/abs/1993MNRAS.265..250D}
}

@software{Dehnen:2014,
       author = {{Dehnen}, Walter},
        title = "{gyrfalcON: N-body code}",
 howpublished = {Astrophysics Source Code Library, record ascl:1402.031},
         year = 2014,
        month = feb,
          eid = {ascl:1402.031},
archivePrefix = {ascl},
       eprint = {1402.031},
       adsurl = {https://ui.adsabs.harvard.edu/abs/2014ascl.soft02031D}
}

@ARTICLE{Bovy:2015,
       author = {{Bovy}, Jo},
        title = "{galpy: A python Library for Galactic Dynamics}",
      journal = {\apjs},
         year = 2015,
        month = feb,
       volume = {216},
       number = {2},
          eid = {29},
        pages = {29},
          doi = {10.1088/0067-0049/216/2/29},
archivePrefix = {arXiv},
       eprint = {1412.3451},
 primaryClass = {astro-ph.GA},
       adsurl = {https://ui.adsabs.harvard.edu/abs/2015ApJS..216...29B}
}

@ARTICLE{Moline:2017,
       author = {{Molin{\'e}}, {\'A}ngeles and {S{\'a}nchez-Conde}, Miguel A. and {Palomares-Ruiz}, Sergio and {Prada}, Francisco},
        title = "{Characterization of subhalo structural properties and implications for dark matter annihilation signals}",
      journal = {\mnras},
         year = 2017,
        month = apr,
       volume = {466},
       number = {4},
        pages = {4974-4990},
          doi = {10.1093/mnras/stx026},
archivePrefix = {arXiv},
       eprint = {1603.04057},
 primaryClass = {astro-ph.CO},
       adsurl = {https://ui.adsabs.harvard.edu/abs/2017MNRAS.466.4974M}
}

@ARTICLE{Valluri:2025,
       author = {{Valluri}, M. and {Fagrelius}, P. and {Koposov}, S.~E. and {Li}, T.~S. and {Gnedin}, Oleg Y. and {Bell}, E.~F. and {Carlberg}, R.~G. and {Cooper}, A.~P. and {Aguilar}, J. and {Ahlen}, S. and {Allende Prieto}, C. and {Belokurov}, V. and {Beraldo e Silva}, L. and {Brooks}, D. and {Bystr{\"o}m}, A. and {Claybaugh}, T. and {Dawson}, K. and {Dey}, A. and {Doel}, P. and {Forero-Romero}, J.~E. and {Gazta{\~n}aga}, E. and {Gontcho A Gontcho}, S. and {Han}, J. and {Honscheid}, K. and {Kisner}, T. and {Kremin}, A. and {Lambert}, A. and {Landriau}, M. and {Le Guillou}, L. and {Levi}, M.~E. and {de la Macorra}, A. and {Manera}, M. and {Martini}, P. and {Medina}, G.~E. and {Meisner}, A. and {Miquel}, R. and {Moustakas}, J. and {Myers}, A.~D. and {Najita}, J. and {Poppett}, C. and {Prada}, F. and {Rezaie}, M. and {Rossi}, G. and {Riley}, A.~H. and {Sanchez}, E. and {Schlegel}, D. and {Schubnell}, M. and {Sprayberry}, D. and {Tarl{\'e}}, G. and {Thomas}, G. and {Weaver}, B.~A. and {Wechsler}, R.~H. and {Zhou}, R. and {Zou}, H.},
        title = "{GD-1 Stellar Stream and Cocoon in the DESI Early Data Release}",
      journal = {\apj},
         year = 2025,
        month = feb,
       volume = {980},
       number = {1},
          eid = {71},
        pages = {71},
          doi = {10.3847/1538-4357/ada690},
archivePrefix = {arXiv},
       eprint = {2407.06336},
 primaryClass = {astro-ph.GA},
       adsurl = {https://ui.adsabs.harvard.edu/abs/2025ApJ...980...71V}
}

@ARTICLE{Chen:2023,
       author = {{Chen}, Yingtian and {Gnedin}, Oleg Y.},
        title = "{Formation of globular clusters in dwarf galaxies of the Local Group}",
      journal = {\mnras},
         year = 2023,
        month = jul,
       volume = {522},
       number = {4},
        pages = {5638-5653},
          doi = {10.1093/mnras/stad1328},
archivePrefix = {arXiv},
       eprint = {2301.08218},
 primaryClass = {astro-ph.GA},
       adsurl = {https://ui.adsabs.harvard.edu/abs/2023MNRAS.522.5638C}
}

@article{Carlsten:2022,
doi = {10.3847/1538-4357/ac457e},
url = {https://dx.doi.org/10.3847/1538-4357/ac457e},
year = {2022},
month = {mar},
publisher = {The American Astronomical Society},
volume = {927},
number = {1},
pages = {44},
author = {Carlsten, Scott G. and Greene, Jenny E. and Beaton, Rachael L. and Greco, Johnny P.},
title = {ELVES II: Globular Clusters and Nuclear Star Clusters of Dwarf Galaxies: the Importance of Environment},
journal = {The Astrophysical Journal},}

@article{Chen:2022,
  author       = {Chen, Yingtian and Gnedin, Oleg Y.},
  title        = {Modeling the kinematics of globular cluster systems},
  journal      = {Monthly Notices of the Royal Astronomical Society},
  volume       = {514},
  number       = {4},
  pages        = {4736--4755},
  year         = {2022},
  month        = {08},
  doi          = {10.1093/mnras/stac1651},
  url          = {https://doi.org/10.1093/mnras/stac1651}
}

@article{Blok:2010,
author = {de Blok, W. J. G.},
title = {The Core-Cusp Problem},
journal = {Advances in Astronomy},
volume = {2010},
number = {1},
pages = {789293},
doi = {https://doi.org/10.1155/2010/789293},
url = {https://onlinelibrary.wiley.com/doi/abs/10.1155/2010/789293},
eprint = {https://onlinelibrary.wiley.com/doi/pdf/10.1155/2010/789293},
year = {2010}
}

@article{WebbBovy:2019,
  author  = {Webb, Jeremy J. and Bovy, Jo},
  title   = {Searching for the GD-1 stream progenitor in Gaia DR2 with direct N-body simulations},
  journal = {Monthly Notices of the Royal Astronomical Society},
  volume  = {485},
  number  = {4},
  pages   = {5929--5938},
  year    = {2019},
  month   = {June},
  doi     = {10.1093/mnras/stz867}
}

@article{Gialluca2021,
  author       = {Gialluca, Megan T. and Naidu, Rohan P. and Bonaca, Ana},
  title        = {Velocity Dispersion of the GD-1 Stellar Stream},
  journal      = {The Astrophysical Journal Letters},
  volume       = {911},
  number       = {2},
  pages        = {L32},
  year         = {2021},
  doi          = {10.3847/2041-8213/abf491}
}

@article{Errani:2025,
doi = {10.3847/1538-4357/ae0328},
url = {https://doi.org/10.3847/1538-4357/ae0328},
year = {2025},
month = {oct},
publisher = {The American Astronomical Society},
volume = {993},
number = {2},
pages = {160},
author = {Errani, Raphaël and Peñarrubia, Jorge and Walker, Matthew G.},
title = {Stellar Mass Segregation in Dark Matter Halos},
journal = {The Astrophysical Journal}
}

@ARTICLE{Kupper:2010,
       author = {{K{\"u}pper}, Andreas H.~W. and {Kroupa}, Pavel and {Baumgardt}, Holger and {Heggie}, Douglas C.},
        title = "{Tidal tails of star clusters}",
      journal = {\mnras},
         year = 2010,
        month = jan,
       volume = {401},
       number = {1},
        pages = {105-120},
          doi = {10.1111/j.1365-2966.2009.15690.x},
archivePrefix = {arXiv},
       eprint = {0909.2619},
 primaryClass = {astro-ph.SR},
       adsurl = {https://ui.adsabs.harvard.edu/abs/2010MNRAS.401..105K}
}

@ARTICLE{Varghese:2011,
       author = {{Varghese}, A. and {Ibata}, R. and {Lewis}, G.~F.},
        title = "{Stellar streams as probes of dark halo mass and morphology: a Bayesian reconstruction}",
      journal = {\mnras},
         year = 2011,
        month = oct,
       volume = {417},
       number = {1},
        pages = {198-215},
          doi = {10.1111/j.1365-2966.2011.19097.x},
archivePrefix = {arXiv},
       eprint = {1106.1765},
 primaryClass = {astro-ph.GA},
       adsurl = {https://ui.adsabs.harvard.edu/abs/2011MNRAS.417..198V}
}

@ARTICLE{Lane:2012,
       author = {{Lane}, Richard R. and {K{\"u}pper}, Andreas H.~W. and {Heggie}, Douglas C.},
        title = "{The tidal tails of 47 Tucanae}",
      journal = {\mnras},
         year = 2012,
        month = jul,
       volume = {423},
       number = {3},
        pages = {2845-2853},
          doi = {10.1111/j.1365-2966.2012.21093.x},
archivePrefix = {arXiv},
       eprint = {1204.2549},
 primaryClass = {astro-ph.GA},
       adsurl = {https://ui.adsabs.harvard.edu/abs/2012MNRAS.423.2845L}
}

@ARTICLE{Kupper:2012,
       author = {{K{\"u}pper}, Andreas H.~W. and {Lane}, Richard R. and {Heggie}, Douglas C.},
        title = "{More on the structure of tidal tails}",
      journal = {\mnras},
         year = 2012,
        month = mar,
       volume = {420},
       number = {3},
        pages = {2700-2714},
          doi = {10.1111/j.1365-2966.2011.20242.x},
archivePrefix = {arXiv},
       eprint = {1111.5013},
 primaryClass = {astro-ph.GA},
       adsurl = {https://ui.adsabs.harvard.edu/abs/2012MNRAS.420.2700K}
}

@ARTICLE{Fardal:2015,
       author = {{Fardal}, Mark A. and {Huang}, Shuiyao and {Weinberg}, Martin D.},
        title = "{Generation of mock tidal streams}",
      journal = {\mnras},
         year = 2015,
        month = sep,
       volume = {452},
       number = {1},
        pages = {301-319},
          doi = {10.1093/mnras/stv1198},
archivePrefix = {arXiv},
       eprint = {1410.1861},
 primaryClass = {astro-ph.GA},
       adsurl = {https://ui.adsabs.harvard.edu/abs/2015MNRAS.452..301F}
}

@article{Roberts:2025,
    author = {Roberts, Daniel and Gieles, Mark and Erkal, Denis and Sanders, Jason L},
    title = {Stellar streams from black hole-rich star clusters},
    journal = {Monthly Notices of the Royal Astronomical Society},
    volume = {538},
    number = {1},
    pages = {454-469},
    year = {2025},
    month = {02},
    issn = {0035-8711},
    doi = {10.1093/mnras/staf321},
    url = {https://doi.org/10.1093/mnras/staf321},
    eprint = {https://academic.oup.com/mnras/article-pdf/538/1/454/62049237/staf321.pdf},
}

@ARTICLE{NFW:1997,
       author = {{Navarro}, Julio F. and {Frenk}, Carlos S. and {White}, Simon D.~M.},
        title = "{A Universal Density Profile from Hierarchical Clustering}",
      journal = {\apj},
         year = 1997,
        month = dec,
       volume = {490},
       number = {2},
        pages = {493-508},
          doi = {10.1086/304888},
archivePrefix = {arXiv},
       eprint = {astro-ph/9611107},
 primaryClass = {astro-ph},
       adsurl = {https://ui.adsabs.harvard.edu/abs/1997ApJ...490..493N}
}

@article{PriceWhelan2018GD1,
  author  = {Price-Whelan, Adrian M. and Bonaca, Ana},
  title   = {Off the Beaten Path: Gaia Reveals GD-1 Stars outside of the Main Stream},
  journal = {The Astrophysical Journal Letters},
  volume  = {863},
  number  = {2},
  pages   = {L20},
  year    = {2018},
  month   = {August},
  doi     = {10.3847/2041-8213/aad7b5}
}

@ARTICLE{Ibata:2020,
       author = {{Ibata}, Rodrigo and {Thomas}, Guillaume and {Famaey}, Benoit and {Malhan}, Khyati and {Martin}, Nicolas and {Monari}, Giacomo},
        title = "{Detection of Strong Epicyclic Density Spikes in the GD-1 Stellar Stream: An Absence of Evidence for the Influence of Dark Matter Subhalos?}",
      journal = {\apj},
         year = 2020,
        month = mar,
       volume = {891},
       number = {2},
          eid = {161},
        pages = {161},
          doi = {10.3847/1538-4357/ab7303},
archivePrefix = {arXiv},
       eprint = {2002.01488},
 primaryClass = {astro-ph.GA},
       adsurl = {https://ui.adsabs.harvard.edu/abs/2020ApJ...891..161I}
}

@article{Malhan2019KshirGD1,
author = {{Malhan}, Khyati and {Ibata}, Rodrigo A.
          and {Carlberg}, Raymond G.
          and {Bellazzini}, Michele
          and {Famaey}, Benoit
          and {Martin}, Nicolas F.},
  title   = {Phase-space Correlation in Stellar Streams of the Milky Way Halo: 
             The Clash of Kshir and GD-1},
  journal = {The Astrophysical Journal Letters},
  volume  = {886},
  number  = {1},
  pages   = {L7},
  year    = {2019},
  month   = {November},
  doi     = {10.3847/2041-8213/ab530e}
}

@article{Carlberg:2020,
  author  = {Carlberg, Raymond G.},
  title   = {The Density Structure of Simulated Stellar Streams},
  journal = {The Astrophysical Journal},
  volume  = {889},
  number  = {2},
  pages   = {107},
  year    = {2020},
  month   = {January},
  doi     = {10.3847/1538-4357/ab61f0}
}

@ARTICLE{Diemer:2019,
       author = {{Diemer}, Benedikt and {Joyce}, Michael},
        title = "{An Accurate Physical Model for Halo Concentrations}",
      journal = {\apj},
         year = 2019,
        month = feb,
       volume = {871},
       number = {2},
          eid = {168},
        pages = {168},
          doi = {10.3847/1538-4357/aafad6},
archivePrefix = {arXiv},
       eprint = {1809.07326},
 primaryClass = {astro-ph.CO},
       adsurl = {https://ui.adsabs.harvard.edu/abs/2019ApJ...871..168D}
}

@article{Helmi:2004,
    author       = {Helmi, Amina},
    title        = {Is the dark halo of our Galaxy spherical?},
    journal      = {Monthly Notices of the Royal Astronomical Society},
    volume       = {351},
    number       = {2},
    pages        = {643--648},
    year         = {2004},
    doi          = {10.1111/j.1365-2966.2004.07812.x}
}

@article{Johnston:2005Sagittarius,
    author       = {Johnston, Kathryn V. and Law, David R. and Majewski, Steven R.},
    title        = {A Two Micron All Sky Survey View of the Sagittarius Dwarf Galaxy. III. Constraints on the Flattening of the Galactic Halo},
    journal      = {The Astrophysical Journal},
    volume       = {619},
    number       = {2},
    pages        = {800--806},
    year         = {2005},
    doi          = {10.1086/426777}
}

@ARTICLE{Law:2010,
       author = {{Law}, David R. and {Majewski}, Steven R.},
        title = "{The Sagittarius Dwarf Galaxy: A Model for Evolution in a Triaxial Milky Way Halo}",
      journal = {\apj},
         year = 2010,
        month = may,
       volume = {714},
       number = {1},
        pages = {229-254},
          doi = {10.1088/0004-637X/714/1/229},
archivePrefix = {arXiv},
       eprint = {1003.1132},
 primaryClass = {astro-ph.GA},
       adsurl = {https://ui.adsabs.harvard.edu/abs/2010ApJ...714..229L}
}

@article{Bovy:2016,
  author       = {Bovy, Jo and Rix, Hans-Walter and Schlafly, Edward F. and Nidever, David L. and Holtzman, Jon A. and Shetrone, Matthew and Beers, Timothy C.},
  title        = {The Stellar Population Structure of the Galactic Disk},
  journal      = {The Astrophysical Journal},
  volume       = {823},
  number       = {1},
  pages        = {30},
  year         = {2016},
  doi          = {10.3847/0004-637X/823/1/30},
  publisher    = {American Astronomical Society},
}

@article{Ibata:2002Substructure,
    author       = {Ibata, R. A. and Lewis, G. F. and Irwin, M. J. and Quinn, T.},
    title        = {Uncovering cold dark matter halo substructure with tidal streams},
    journal      = {Monthly Notices of the Royal Astronomical Society},
    volume       = {332},
    number       = {4},
    pages        = {915--920},
    year         = {2002},
    doi          = {10.1046/j.1365-8711.2002.05358.x}
}

@article{Johnston:2002LumpyHalo,
    author       = {Johnston, Kathryn V. and Spergel, David N. and Haydn, Christian},
    title        = {How Lumpy Is the Milky Way’s Dark Matter Halo?},
    journal      = {The Astrophysical Journal},
    volume       = {570},
    number       = {2},
    pages        = {656--664},
    year         = {2002},
    doi          = {10.1086/339791}
}

@ARTICLE{Gaskins&Valluri:2008,
       author = {{Siegal-Gaskins}, Jennifer M. and {Valluri}, Monica},
        title = "{Signatures of {\ensuremath{\Lambda}}CDM Substructure in Tidal Debris}",
      journal = {\apj},
         year = 2008,
        month = jul,
       volume = {681},
       number = {1},
        pages = {40-52},
          doi = {10.1086/587450},
archivePrefix = {arXiv},
       eprint = {0710.0385},
 primaryClass = {astro-ph},
       adsurl = {https://ui.adsabs.harvard.edu/abs/2008ApJ...681...40S}
}

@ARTICLE{Carlberg&Grillmair:2013,
       author = {{Carlberg}, R.~G. and {Grillmair}, C.~J.},
        title = "{Gaps in the GD-1 Star Stream}",
      journal = {\apj},
         year = 2013,
        month = may,
       volume = {768},
       number = {2},
          eid = {171},
        pages = {171},
          doi = {10.1088/0004-637X/768/2/171},
archivePrefix = {arXiv},
       eprint = {1303.4342},
 primaryClass = {astro-ph.CO},
       adsurl = {https://ui.adsabs.harvard.edu/abs/2013ApJ...768..171C}
}

@ARTICLE{Nibauer:2025,
       author = {{Nibauer}, Jacob and {Bonaca}, Ana},
        title = "{Galactic Accelerations from the GD-1 Stream Suggest a Tilted Dark Matter Halo}",
      journal = {\apjl},
         year = 2025,
        month = may,
       volume = {985},
       number = {1},
          eid = {L22},
        pages = {L22},
          doi = {10.3847/2041-8213/add0a9},
archivePrefix = {arXiv},
       eprint = {2504.07187},
 primaryClass = {astro-ph.GA},
       adsurl = {https://ui.adsabs.harvard.edu/abs/2025ApJ...985L..22N}
}

@ARTICLE{Yoon:2011,
       author = {{Yoon}, Joo Heon and {Johnston}, Kathryn V. and {Hogg}, David W.},
        title = "{Clumpy Streams from Clumpy Halos: Detecting Missing Satellites with Cold Stellar Structures}",
      journal = {\apj},
         year = 2011,
        month = apr,
       volume = {731},
       number = {1},
          eid = {58},
        pages = {58},
          doi = {10.1088/0004-637X/731/1/58},
archivePrefix = {arXiv},
       eprint = {1012.2884},
 primaryClass = {astro-ph.GA},
       adsurl = {https://ui.adsabs.harvard.edu/abs/2011ApJ...731...58Y}
}

@ARTICLE{Tavangar:2025,
       author = {{Tavangar}, Kiyan and {Price-Whelan}, Adrian M.},
        title = "{Inferring the Density and Membership of Stellar Streams with Flexible Models: The GD-1 Stream in Gaia Data Release 3}",
      journal = {\apj},
         year = 2025,
        month = jul,
       volume = {988},
       number = {1},
          eid = {45},
        pages = {45},
          doi = {10.3847/1538-4357/addd1c},
archivePrefix = {arXiv},
       eprint = {2502.13236},
 primaryClass = {astro-ph.GA},
       adsurl = {https://ui.adsabs.harvard.edu/abs/2025ApJ...988...45T}
}

@misc{Cook:2026,
      title={Modeling Globular Cluster Stellar Streams with a Basis-Expansion N-body Code}, 
      author={Brian T. Cook and Kerwann Tep and Carl L. Rodriguez and Leah English and Tjitske Starkenburg and Robyn Sanderson and Newlin C. Weatherford and Sarah Pearson and Nondh Panithanpaisal},
      year={2026},
      eprint={2602.13385},
      archivePrefix={arXiv},
      primaryClass={astro-ph.GA},
      url={https://arxiv.org/abs/2602.13385}, 
}

@ARTICLE{Carlberg:2023,
       author = {{Carlberg}, Raymond G. and {Agler}, Hayley},
        title = "{Subhalo Spreading of Thin Tidal Star Streams}",
      journal = {\apj},
         year = 2023,
        month = aug,
       volume = {953},
       number = {1},
          eid = {99},
        pages = {99},
          doi = {10.3847/1538-4357/ace4be},
       adsurl = {https://ui.adsabs.harvard.edu/abs/2023ApJ...953...99C}
}

@ARTICLE{Price-Whelan:2017,
       author = {{Price-Whelan}, Adrian M.},
        title = "{Gala: A Python package for galactic dynamics}",
      journal = {The Journal of Open Source Software},
         year = 2017,
        month = oct,
       volume = {2},
          eid = {388},
        pages = {388},
          doi = {10.21105/joss.00388},
       adsurl = {https://ui.adsabs.harvard.edu/abs/2017JOSS....2..388P}
}

@ARTICLE{Zhang:2025,
       author = {{Zhang}, Xingyu and {Yu}, Hai-Bo and {Yang}, Daneng and {Nadler}, Ethan O.},
        title = "{The GD-1 Stellar Stream Perturber as a Core-collapsed Self-interacting Dark Matter Halo}",
      journal = {\apjl},
         year = 2025,
        month = jan,
       volume = {978},
       number = {2},
          eid = {L23},
        pages = {L23},
          doi = {10.3847/2041-8213/ada02b},
archivePrefix = {arXiv},
       eprint = {2409.19493},
 primaryClass = {astro-ph.GA},
       adsurl = {https://ui.adsabs.harvard.edu/abs/2025ApJ...978L..23Z}
}

@ARTICLE{Bonaca:2014,
       author = {{Bonaca}, Ana and {Geha}, Marla and {K{\"u}pper}, Andreas H.~W. and {Diemand}, J{\"u}rg and {Johnston}, Kathryn V. and {Hogg}, David W.},
        title = "{Milky Way Mass and Potential Recovery Using Tidal Streams in a Realistic Halo}",
      journal = {\apj},
         year = 2014,
        month = nov,
       volume = {795},
       number = {1},
          eid = {94},
        pages = {94},
          doi = {10.1088/0004-637X/795/1/94},
archivePrefix = {arXiv},
       eprint = {1406.6063},
 primaryClass = {astro-ph.GA},
       adsurl = {https://ui.adsabs.harvard.edu/abs/2014ApJ...795...94B}
}

@article{Gibbons:2014,
    author = {Gibbons, S. L. J. and Belokurov, V. and Evans, N. W.},
    title = {‘Skinny Milky Way please’, says Sagittarius},
    journal = {Monthly Notices of the Royal Astronomical Society},
    volume = {445},
    number = {4},
    pages = {3788-3802},
    year = {2014},
    month = {12},
    issn = {0035-8711},
    doi = {10.1093/mnras/stu1986},
    url = {https://doi.org/10.1093/mnras/stu1986},
    eprint = {https://academic.oup.com/mnras/article-pdf/445/4/3788/6087753/stu1986.pdf},
}

@ARTICLE{Springel:2008,
       author = {{Springel}, V. and {Wang}, J. and {Vogelsberger}, M. and {Ludlow}, A. and {Jenkins}, A. and {Helmi}, A. and {Navarro}, J.~F. and {Frenk}, C.~S. and {White}, S.~D.~M.},
        title = "{The Aquarius Project: the subhaloes of galactic haloes}",
      journal = {\mnras},
         year = 2008,
        month = dec,
       volume = {391},
       number = {4},
        pages = {1685-1711},
          doi = {10.1111/j.1365-2966.2008.14066.x},
archivePrefix = {arXiv},
       eprint = {0809.0898},
 primaryClass = {astro-ph},
       adsurl = {https://ui.adsabs.harvard.edu/abs/2008MNRAS.391.1685S}
}

@ARTICLE{diemand:2008,
       author = {{Diemand}, J. and {Kuhlen}, M. and {Madau}, P. and {Zemp}, M. and {Moore}, B. and {Potter}, D. and {Stadel}, J.},
        title = "{Clumps and streams in the local dark matter distribution}",
      journal = {\nat},
         year = 2008,
        month = aug,
       volume = {454},
       number = {7205},
        pages = {735-738},
          doi = {10.1038/nature07153},
archivePrefix = {arXiv},
       eprint = {0805.1244},
 primaryClass = {astro-ph},
       adsurl = {https://ui.adsabs.harvard.edu/abs/2008Natur.454..735D}
}

@ARTICLE{Banik:2018,
       author = {{Banik}, Nilanjan and {Bertone}, Gianfranco and {Bovy}, Jo and {Bozorgnia}, Nassim},
        title = "{Probing the nature of dark matter particles with stellar streams}",
      journal = {\jcap},
         year = 2018,
        month = jul,
       volume = {2018},
       number = {7},
          eid = {061},
        pages = {061},
          doi = {10.1088/1475-7516/2018/07/061},
archivePrefix = {arXiv},
       eprint = {1804.04384},
 primaryClass = {astro-ph.CO},
       adsurl = {https://ui.adsabs.harvard.edu/abs/2018JCAP...07..061B}
}

@ARTICLE{Banik:2021,
       author = {{Banik}, Nilanjan and {Bovy}, Jo and {Bertone}, Gianfranco and {Erkal}, Denis and {de Boer}, T.~J.~L.},
        title = "{Novel constraints on the particle nature of dark matter from stellar streams}",
      journal = {\jcap},
         year = 2021,
        month = oct,
       volume = {2021},
       number = {10},
          eid = {043},
        pages = {043},
          doi = {10.1088/1475-7516/2021/10/043},
archivePrefix = {arXiv},
       eprint = {1911.02663},
 primaryClass = {astro-ph.GA},
       adsurl = {https://ui.adsabs.harvard.edu/abs/2021JCAP...10..043B}
}

@ARTICLE{Arora:2026,
       author = {{Arora}, Arpit and {Ferguson}, Peter S. and {Nibauer}, Jacob and
                 {Shipp}, Nora and {Reddy}, Videep and {Vasiliev}, Eugene and
                 {Kohm}, Jack and {Marin}, Laurella C. and
                 {Price-Whelan}, Adrian M. and {Erkal}, Denis and
                 {Pearson}, Sarah and {Wetzel}, Andrew and
                 {Bailin}, Jeremy and {Feldmann}, Robert},
        title = "{No Stream Left Unscathed: The imprint of a host galaxy}",
      journal = {arXiv e-prints},
         year = 2026,
        month = may,
          eid = {arXiv:2605.16200},
        pages = {arXiv:2605.16200},
archivePrefix = {arXiv},
       eprint = {2605.16200},
 primaryClass = {astro-ph.GA}
}

@ARTICLE{Brooks:2025,
       author = {{Brooks}, Richard A.~N. and {Garavito-Camargo}, Nicol{\'a}s and {Johnston}, Kathryn V. and {Price-Whelan}, Adrian M. and {Sanders}, Jason L. and {Lilleengen}, Sophia},
        title = "{LMC Calls, Milky Way Halo Answers: Disentangling the Effects of the MW─LMC Interaction on Stellar Stream Populations}",
      journal = {\apj},
         year = 2025,
        month = jan,
       volume = {978},
       number = {1},
          eid = {79},
        pages = {79},
          doi = {10.3847/1538-4357/ad93a7},
archivePrefix = {arXiv},
       eprint = {2410.02574},
 primaryClass = {astro-ph.GA},
       adsurl = {https://ui.adsabs.harvard.edu/abs/2025ApJ...978...79B}
}

@ARTICLE{Erkal:2017,
       author = {{Erkal}, Denis and {Koposov}, Sergey E. and {Belokurov}, Vasily},
        title = "{A sharper view of Pal 5's tails: discovery of stream perturbations with a novel non-parametric technique}",
      journal = {\mnras},
         year = 2017,
        month = sep,
       volume = {470},
       number = {1},
        pages = {60-84},
          doi = {10.1093/mnras/stx1208},
archivePrefix = {arXiv},
       eprint = {1609.01282},
 primaryClass = {astro-ph.GA},
       adsurl = {https://ui.adsabs.harvard.edu/abs/2017MNRAS.470...60E}
}

@ARTICLE{Pearson:2017,
       author = {{Pearson}, Sarah and {Price-Whelan}, Adrian M. and {Johnston}, Kathryn V.},
        title = "{Gaps and length asymmetry in the stellar stream Palomar 5 as effects of Galactic bar rotation}",
      journal = {Nature Astronomy},
         year = 2017,
        month = aug,
       volume = {1},
        pages = {633-639},
          doi = {10.1038/s41550-017-0220-3},
archivePrefix = {arXiv},
       eprint = {1703.04627},
 primaryClass = {astro-ph.GA},
       adsurl = {https://ui.adsabs.harvard.edu/abs/2017NatAs...1..633P}
}

@ARTICLE{Price-Whelan:2016,
       author = {{Price-Whelan}, Adrian M. and {Johnston}, Kathryn V. and {Valluri}, Monica and {Pearson}, Sarah and {K{\"u}pper}, Andreas H.~W. and {Hogg}, David W.},
        title = "{Chaotic dispersal of tidal debris}",
      journal = {\mnras},
         year = 2016,
        month = jan,
       volume = {455},
       number = {1},
        pages = {1079-1098},
          doi = {10.1093/mnras/stv2383},
archivePrefix = {arXiv},
       eprint = {1507.08662},
 primaryClass = {astro-ph.GA},
       adsurl = {https://ui.adsabs.harvard.edu/abs/2016MNRAS.455.1079P}
}

@ARTICLE{Yavetz:2021,
       author = {{Yavetz}, Tomer D. and {Johnston}, Kathryn V. and {Pearson}, Sarah and {Price-Whelan}, Adrian M. and {Weinberg}, Martin D.},
        title = "{Separatrix divergence of stellar streams in galactic potentials}",
      journal = {\mnras},
         year = 2021,
        month = feb,
       volume = {501},
       number = {2},
        pages = {1791-1802},
          doi = {10.1093/mnras/staa3687},
archivePrefix = {arXiv},
       eprint = {2011.11919},
 primaryClass = {astro-ph.GA},
       adsurl = {https://ui.adsabs.harvard.edu/abs/2021MNRAS.501.1791Y}
}

@ARTICLE{Boylan-Kolchin:2017,
       author = {{Boylan-Kolchin}, Michael},
        title = "{The globular cluster-dark matter halo connection}",
      journal = {\mnras},
         year = 2017,
        month = dec,
       volume = {472},
       number = {3},
        pages = {3120-3130},
          doi = {10.1093/mnras/stx2164},
archivePrefix = {arXiv},
       eprint = {1705.01548},
 primaryClass = {astro-ph.GA},
       adsurl = {https://ui.adsabs.harvard.edu/abs/2017MNRAS.472.3120B}
}

@ARTICLE{Forbes:2018,
       author = {{Forbes}, Duncan A. and {Read}, Justin I. and {Gieles}, Mark and {Collins}, Michelle L.~M.},
        title = "{Extending the globular cluster system-halo mass relation to the lowest galaxy masses}",
      journal = {\mnras},
         year = 2018,
        month = dec,
       volume = {481},
       number = {4},
        pages = {5592-5605},
          doi = {10.1093/mnras/sty2584},
archivePrefix = {arXiv},
       eprint = {1809.07831},
 primaryClass = {astro-ph.GA},
       adsurl = {https://ui.adsabs.harvard.edu/abs/2018MNRAS.481.5592F}
}

@ARTICLE{Doppel:2023,
       author = {{Doppel}, Jessica E. and {Sales}, Laura V. and {Nelson}, Dylan and {Pillepich}, Annalisa and {Abadi}, Mario G. and {Peng}, Eric W. and {Marinacci}, Federico and {Naiman}, Jill and {Torrey}, Paul and {Vogelsberger}, Mark and {Weinberger}, Rainer and {Hernquist}, Lars},
        title = "{Modelling globular clusters in the TNG50 simulation: predictions from dwarfs to giant galaxies}",
      journal = {\mnras},
         year = 2023,
        month = jan,
       volume = {518},
       number = {2},
        pages = {2453-2470},
          doi = {10.1093/mnras/stac2818},
archivePrefix = {arXiv},
       eprint = {2209.11759},
 primaryClass = {astro-ph.GA},
       adsurl = {https://ui.adsabs.harvard.edu/abs/2023MNRAS.518.2453D}
}

@article{Fritsch:1984,
author = {Fritsch, F. N. and Butland, J.},
title = {A Method for Constructing Local Monotone Piecewise Cubic Interpolants},
journal = {SIAM Journal on Scientific and Statistical Computing},
volume = {5},
number = {2},
pages = {300-304},
year = {1984},
doi = {10.1137/0905021},

URL = {https://doi.org/10.1137/0905021},
eprint = { https://doi.org/10.1137/0905021 }
}

@ARTICLE{Virtanen:2020,
       author = {{Virtanen}, Pauli and {Gommers}, Ralf and {Oliphant}, Travis E. and {Haberland}, Matt and {Reddy}, Tyler and {Cournapeau}, David and {Burovski}, Evgeni and {Peterson}, Pearu and {Weckesser}, Warren and {Bright}, Jonathan and {van der Walt}, St{\'e}fan J. and {Brett}, Matthew and {Wilson}, Joshua and {Millman}, K. Jarrod and {Mayorov}, Nikolay and {Nelson}, Andrew R.~J. and {Jones}, Eric and {Kern}, Robert and {Larson}, Eric and {Carey}, C.~J. and {Polat}, {\.I}lhan and {Feng}, Yu and {Moore}, Eric W. and {VanderPlas}, Jake and {Laxalde}, Denis and {Perktold}, Josef and {Cimrman}, Robert and {Henriksen}, Ian and {Quintero}, E.~A. and {Harris}, Charles R. and {Archibald}, Anne M. and {Ribeiro}, Ant{\^o}nio H. and {Pedregosa}, Fabian and {van Mulbregt}, Paul and {SciPy 1.  0 Contributors}},
        title = "{SciPy 1.0: fundamental algorithms for scientific computing in Python}",
      journal = {Nature Medicine},
         year = 2020,
        month = feb,
       volume = {17},
        pages = {261-272},
          doi = {10.1038/s41592-019-0686-2},
archivePrefix = {arXiv},
       eprint = {1907.10121},
 primaryClass = {cs.MS},
       adsurl = {https://ui.adsabs.harvard.edu/abs/2020NaMet..17..261V}
}

@article{Green:2019,
    author = {Green, Sheridan B and van den Bosch, Frank C},
    title = {The tidal evolution of dark matter substructure – I. subhalo density profiles},
    journal = {Monthly Notices of the Royal Astronomical Society},
    volume = {490},
    number = {2},
    pages = {2091-2101},
    year = {2019},
    month = {12},
    issn = {0035-8711},
    doi = {10.1093/mnras/stz2767},
    url = {https://doi.org/10.1093/mnras/stz2767},
    eprint = {https://academic.oup.com/mnras/article-pdf/490/2/2091/30225482/stz2767.pdf},
}

@ARTICLE{Errani:2021,
       author = {{Errani}, Rapha{\"e}l and {Navarro}, Julio F.},
        title = "{The asymptotic tidal remnants of cold dark matter subhaloes}",
      journal = {\mnras},
         year = 2021,
        month = jul,
       volume = {505},
       number = {1},
        pages = {18-32},
          doi = {10.1093/mnras/stab1215},
archivePrefix = {arXiv},
       eprint = {2011.07077},
 primaryClass = {astro-ph.GA},
       adsurl = {https://ui.adsabs.harvard.edu/abs/2021MNRAS.505...18E}
}

@article{Read:2006,
    author = {Read, J. I. and Wilkinson, M. I. and Evans, N. W. and Gilmore, G. and Kleyna, Jan T.},
    title = {The tidal stripping of satellites},
    journal = {Monthly Notices of the Royal Astronomical Society},
    volume = {366},
    number = {2},
    pages = {429-437},
    year = {2006},
    month = {02},
    issn = {0035-8711},
    doi = {10.1111/j.1365-2966.2005.09861.x},
    url = {https://doi.org/10.1111/j.1365-2966.2005.09861.x},
    eprint = {https://academic.oup.com/mnras/article-pdf/366/2/429/4047496/366-2-429.pdf},
}

@ARTICLE{Sales:2022,
       author = {{Sales}, Laura V. and {Wetzel}, Andrew and {Fattahi}, Azadeh},
        title = "{Baryonic solutions and challenges for cosmological models of dwarf galaxies}",
      journal = {Nature Astronomy},
         year = 2022,
        month = jun,
       volume = {6},
        pages = {897-910},
          doi = {10.1038/s41550-022-01689-w},
archivePrefix = {arXiv},
       eprint = {2206.05295},
 primaryClass = {astro-ph.GA},
       adsurl = {https://ui.adsabs.harvard.edu/abs/2022NatAs...6..897S}
}

@misc{Emma:2026,
      title={Characterizing the GD-1 Stream with DESI DR2 Data: Thin Stream and Hot Cocoon}, 
      author={Emma Jarvis and Ting S. Li and Sergey E. Koposov and Raymond G. Carlberg and Monica Valluri and Nasser Mohammed and J. Aguilar and S. Ahlen and Carlos Allende Prieto and Leandro Beraldo e Silva and D. Bianchi and D. Brooks and Amanda Byström and T. Claybaugh and A. P. Cooper and A. Cuceu and A. de la Macorra and Arjun Dey and Biprateep Dey and P. Doel and J. E. Forero-Romero and E. Gaztañaga and Oleg Y. Gnedin and Satya Gontcho A Gontcho and G. Gutierrez and K. Honscheid and R. Joyce and R. Kehoe and T. Kisner and Namitha Kizhuprakkat and A. Kremin and Mika Lambert and M. Landriau and L. Le Guillou and Gustavo E. Medina and A. Meisner and R. Miquel and S. Nadathur and Joan Najita and N. Palanque-Delabrouille and W. J. Percival and F. Prada and I. Pérez-Ràfols and Tian Qiu and Alexander H. Riley and Constance M. Rockosi and G. Rossi and E. Sanchez and Nathan Sandford and E. F. Schlafly and D. Schlegel and J. Silber and D. Sprayberry and G. Tarlé and B. A. Weaver and R. Zhou and H. Zou},
      year={2026},
      eprint={2604.20958},
      archivePrefix={arXiv},
      primaryClass={astro-ph.GA},
      url={https://arxiv.org/abs/2604.20958}, 
}

@ARTICLE{Power:2003,
       author = {{Power}, C. and {Navarro}, J.~F. and {Jenkins}, A. and {Frenk}, C.~S. and {White}, S.~D.~M. and {Springel}, V. and {Stadel}, J. and {Quinn}, T.},
        title = "{The inner structure of {\ensuremath{\Lambda}}CDM haloes - I. A numerical convergence study}",
      journal = {\mnras},
         year = 2003,
        month = jan,
       volume = {338},
       number = {1},
        pages = {14-34},
          doi = {10.1046/j.1365-8711.2003.05925.x},
archivePrefix = {arXiv},
       eprint = {astro-ph/0201544},
 primaryClass = {astro-ph},
       adsurl = {https://scixplorer.org/abs/2003MNRAS.338...14P}
}
\end{document}